\documentclass[11pt,letterpaper]{article}
\usepackage[T1]{fontenc}
\usepackage{lmodern,microtype}
\usepackage[margin=1in]{geometry}
\usepackage{amsmath,amssymb,amsthm,mathtools,bm}
\usepackage{graphicx,booktabs,multirow,adjustbox,caption}
\usepackage{xcolor,tikz}
\usetikzlibrary{arrows.meta,calc}
\usepackage[normalem]{ulem}
\usepackage[round,authoryear]{natbib}
\usepackage{url}
\usepackage[hidelinks,pdfauthor={Yunxuan Ma},pdftitle={Advancing Revenue Certificates for DSIC Auction Design}]{hyperref}
\usepackage[capitalize,noabbrev]{cleveref}
\allowdisplaybreaks[1]
\newtheorem{theorem}{Theorem}[section]
\newtheorem{lemma}[theorem]{Lemma}
\newtheorem{proposition}[theorem]{Proposition}
\crefname{appendix}{Appendix}{Appendices}
\Crefname{appendix}{Appendix}{Appendices}

\newcommand{\OPT}{\mathrm{OPT}}

\definecolor{addcolor}{rgb}{1,0,0}
\definecolor{delcolor}{rgb}{0,0,1}
\newcommand{\V}{\mathbf V}
\newcommand{\vx}{\mathbf x}
\newcommand{\vv}{\mathbf v}
\newcommand{\vw}{\mathbf w}
\newcommand{\E}{\mathbb E}
\newcommand{\Prob}{\mathbb P}
\newcommand{\pos}[1]{\left(#1\right)_{+}}
\newcommand{\ind}{\mathbf 1}
\newcommand{\UD}{\mathrm{UD}}
\newcommand{\U}{\mathrm U}
\newcommand{\B}{\mathrm B}
\newcommand{\Irr}{\mathrm I}
\newcommand{\ds}{\mathrm{DSIC}}
\newcommand{\dx}{\,\mathrm d}

\newcommand{\MeanGap}{0.99}

\newcommand{\WithinOne}{9}
\newcommand{\WithinTenth}{3}
\newcommand{\Worst}{$\mathrm{I}_{3,5}$}
\newcommand{\WorstGap}{2.76}
\newcommand{\FiveGap}{1.55}
\newcommand{\TenGap}{0.61}

\newcommand{\AllGap}{1.54}
\newcommand{\AllImprove}{95.14}
\newcommand{\AllDetGap}{4.89}
\newcommand{\AddTenGap}{3.58}

\title{Advancing Revenue Certificates for DSIC Auction Design}
\author{Yunxuan Ma\thanks{I used GPT 6.3 Astra to assist with the derivations, implementation, numerical checks, literature review and drafting of this manuscript.}}
\date{December 30, 2026}
\begin{document}
\maketitle

\begin{abstract}
We study the problem of computing tighter revenue upper bounds for dominant-strategy incentive compatible (DSIC) auctions. We construct scores on each fixed-rival type space and bound their expected feasible maximum by finite sums. A local correction accounts for imperfect balance of the score adjustments. For additive bidders, conditioning on coarse rival information reduces evaluation to merging score distributions. For uniform unit-demand bidders, retaining rival favorites and a single outside maximum reduces the dimension and permits explicit deductions for conflicts. We also derive exact revenues for matching auctions with entry fees. {Our experiments cover {up to 3 buyers and 10 goods}{}. For additive buyers, the revenue bound allows general independent valuation distributions with positive densities almost everywhere on bounded intervals.} Across {nineteen}{} continuous settings, the mean logarithmic gap between the verified upper bound and a feasible revenue lower endpoint is {$\AllGap\%$}{}. This closes {$\AllImprove\%$}{} of the logarithmic gap to expected efficient welfare on average. {Eight lower}{} endpoints use simultaneous confidence guarantees. Using only deterministic endpoints gives a mean gap of {$\AllDetGap\%$}{}.

\end{abstract}
\section{Introduction}\label{sec:intro}

We study the problem of computing tighter revenue upper bounds for dominant-strategy incentive compatible (DSIC) auctions. Specifically, one would like to compute a bound $\mathrm{Rev}_{\mathrm{upper}}$ such that for every DSIC auction $M$, $\mathrm{Rev}_{\mathrm{upper}} \ge \mathrm{Rev}(M)$, where $\mathrm{Rev}(M)$ denotes the expected revenue of the seller in auction $M$. The goal of this paper is to minimize the value of $\mathrm{Rev}_{\mathrm{upper}}$.

For one item, virtual values reduce the revenue problem to a comparison of scores \citep{myerson1981optimal}. With several items a bidder can change many bids at once, and the goods a seller could offer to that bidder depend on the other bids. These interactions make it costly to compute a sharp bound. For example, a grid with $L$ intervals per value has $L^{nm}$ report profiles for $n$ bidders and $m$ items. Even after solving a finite problem, one must justify a bound for all the values between grid points.

We exploit the fact that truthfulness holds for each fixed report of the other bidders. We assign a different score function to each coarse description of the competition. When each bidder's bids are summarized separately, the remaining variation is independent across bidders conditional on those summaries. We can therefore evaluate competition for an item by merging one-dimensional score distributions. For unit demand we retain the identities of rivals' favorite goods and account for the revenue lost when several bidders need the same good.

We separate numerical search from verification on the continuous type space. An explicit correction keeps a candidate bound valid even if the optimization stops early. {We evaluate auctions with {up to 3 buyers and 10 goods}{}. Our additive model permits general independent valuation distributions, including irregular distributions and densities that diverge at the endpoints.} Paired with revenues of feasible auctions, our certificates close an average of {$\AllImprove\%$}{} of the logarithmic interval up to efficient welfare.

{
\subsection{Further Related Works}\label{sec:close}

Bayesian incentive compatibility (BIC) requires each bidder to maximize her expected utility by reporting truthfully when her rivals do so. Any upper bound for BIC revenue therefore applies to DSIC revenue. For additive bidders, \citet{hexagon:2612.11091v1} prices the supply of each good and splits interim utility across goods. This reduces verification to a family of one-dimensional threshold problems and allows dependence among a bidder's values. The distinction between the two revenue targets matters even for independent uniform values. \citet{yin2026optimalmultiitemauctionscost} proves a strict revenue loss from imposing DSIC with at least two bidders and two goods. We retain the incentive constraints at each fixed rival report so that the score assigned to a bid can depend on the competition it faces.

\citet{jiang2026duality} learn DSIC dual multipliers with a network that enforces flow conservation and lift certificates across discretizations. Our search assigns numbers to shared faces of adjacent cells. These numbers define a field throughout the continuous type space. Its local imbalance can be charged to the bound explicitly, and its integration grid can be refined without repeating the search.

For two uniform bidders and two goods, \citet{atashbar2026dsic} expresses optimal DSIC revenue as the limit of decreasing finite bounds. \citet{sun2026randomizedmenumechanismtwobidder} gives a lower bound by constructing a randomized menu conditional on the rival's bids. More generally, \citet{atashbar2026general} constructs optimal auctions by a limiting argument for additive and unit-demand bidders, with finite-stage bounds even for joint densities positive almost everywhere on a box. For independent values, we can evaluate competition for an item by grouping reports that induce the same conditional score distribution. \Cref{app:related} discusses broader connections to mechanism design and numerical optimization.
}

\section{Model and objective}\label{sec:model}

A seller has one copy of each good in $[m]=\{1,\ldots,m\}$. Bidder $i\in[n]$ privately observes $\vv_i=(v_{i1},\ldots,v_{im})$. Her value $v_i(A)$ for a nonempty set $A$ is $\sum_{j\in A}v_{ij}$ under additivity and $\max_{j\in A}v_{ij}$ under unit demand. The empty set is worth zero. Reports range over the full type box. Random types $\V_i$ are independent across bidders. In the additive model the coordinates are independent, with absolutely continuous distribution functions $F_{ij}$ on $[0,b_{ij}]$ and densities $f_{ij}>0$ almost everywhere in the interior. The unit-demand calculations use independent uniform coordinates on $[0,1]$.

A direct auction draws disjoint allocations and charges transfers. Let $x_{ij}(\vv)$ be the probability of giving item $j$ to bidder $i$ and $p_i(\vv)$ her expected payment to the seller, both conditional on the reports $\vv$. We require measurable rules and integrable transfers. Under unit demand we can retain just a reported favorite in each allocated nonempty set, with fixed tie breaking. This preserves truthful values and can only decrease the value of a deviation. Thus $\sum_i x_{ij}\le 1$ for every item and, under unit demand, $\sum_j x_{ij}\le 1$ for every bidder. In either case truthful utility is
\[
 u_i(\vv_i;\vv_{-i})=\vv_i\cdot\vx_i(\vv_i,\vv_{-i})-p_i(\vv_i,\vv_{-i}).
\]
For every $i$, $\vv$ and alternative report $\vw_i$, we impose
\begin{align}
 u_i(\vv_i;\vv_{-i})&\ge \vv_i\cdot\vx_i(\vw_i,\vv_{-i})-p_i(\vw_i,\vv_{-i}),\label{eq:dsic}\\
 u_i(\vv_i;\vv_{-i})&\ge 0.\label{eq:ir}
\end{align}
These are DSIC and ex post individual rationality (IR), taking expectations only over the auction's randomness. We do not require truthfulness for each random seed.

Write $\OPT_{\ds}$ for the supremum of $\E\sum_i p_i(\V)$ over such auctions. A feasible auction of revenue at least $L_{\rm rev}$ gives a lower endpoint. An upper certificate is a finite collection of numbers with a checkable implication $\OPT_{\ds}\le U_{\rm rev}$. The reference upper bound is
\begin{equation}\label{eq:welfare}
 W=\E\max_{A_1,\ldots,A_n\ \mathrm{disjoint}}\sum_i v_i(A_i),
\end{equation}
where the values inside the expectation are random. This is expected social surplus under an efficient assignment. Summing \eqref{eq:ir} proves $\OPT_{\ds}\le W$. For additive values $W=\sum_j\E\max_i V_{ij}$. Under unit demand the maximization is a matching problem.

\section{Revenue certificates}\label{sec:cert}

\subsection{Conditioning on the competition}
The certificate consists of a grid, a rule for summarizing rival bids, and one array of numbers on the grid faces for each summary. The grid represents functions used in a revenue inequality. Bids and deviations remain continuous. We first prove the inequality, then describe the finite calculation that verifies its right-hand side.

For bidder $i$, choose a finite signal of $\vv_{-i}$, for instance the intervals containing each rival bid. No signal used to choose bidder $i$'s field may depend on $\vv_i$. Fix that signal and suppress $i$ in the notation. Partition each own coordinate into intervals of positive probability. For each coordinate $j$ and each line of cells parallel to it, put a signed number $R_j$ on every face perpendicular to the line. Set the two outer values to zero. Neighboring intervals use the same value on their common face.

On an interval $[\ell,r]$ of this line, with endpoint values $R^-,R^+$, put
\begin{align}
 a_j&=\frac{R^+-R^-}{F_j(r)-F_j(\ell)},&
 R_j(\vv)&=R^-+a_j\big(F_j(v_j)-F_j(\ell)\big),&
 s_j(\vv)&=v_j+\frac{R_j(\vv)}{f_j(v_j)}.\label{eq:score}
\end{align}
The field $R_j$ describes a transfer of weight along this coordinate. The score $s_j$ incorporates the transfer into the value of allocating item $j$. Values of $s_j$ at null sets where the density vanishes are immaterial. Only continuity in the direction of the line is required.

\begin{theorem}[Revenue bound from face values]\label{thm:bound}
Let $\mathcal A$ be the finite set of feasible deterministic assignments, represented by incidence matrices. Choose any bounded fields satisfying the boundary and interpolation rules above, separately for each bidder and rival signal. Then
\begin{equation}\label{eq:bound}
 \OPT_{\ds}\ \le\
 \E\!\left[\max_{A\in\mathcal A}\sum_{i,j}s_{ij}(\V)A_{ij}\right]
 +\sum_i H_i\,\E\pos{\sum_j a_{ij}(\V)-1}.
\end{equation}
Here $H_i=\sum_j b_{ij}$ for additive values and $H_i=1$ for uniform unit demand. The same calculation applies after a reduction of the type space if the reduced allocation is feasible for the maximization used in the bound and satisfies \eqref{eq:dsic}--\eqref{eq:ir} on that space.
\end{theorem}

\begin{proof}
Fix a bidder and all rival reports. By \eqref{eq:dsic}, $u$ is the supremum over reports $\vw$ of $\vv\cdot\vx(\vw)-p(\vw)$. In particular it is convex, $\vx(\vv)$ is a subgradient, and slopes on each coordinate lie in $[0,1]$. The function is absolutely continuous along every coordinate line with derivative $x_j$ almost everywhere there. Also $u(\vv)\ge u(0)$ by deviating to zero, and $u(\vv)-u(0)\le\vv\cdot\vx(\vv)$ by applying \eqref{eq:dsic} at zero. Adding $u(0)\ge0$ to every payment on this slice preserves incentives and IR. We can bound the resulting larger revenue with $0\le u\le H_i$.

Integrate along coordinate $j$ with the other coordinates fixed. The shared face values cancel at internal endpoints and the outer terms vanish, so
\[
 \int_0^{b_j} R_j x_j\dx v_j
 =-\int_0^{b_j} u\,a_j f_j\dx v_j .
\]
The score is integrable because its possibly unbounded part has absolute first moment $\int |R_j|\dx v_j$ on each line. Averaging over the remaining coordinates and using $p=\vv\cdot\vx-u$ gives
\begin{equation}\label{eq:balance}
 \E\!\left[\sum_j s_jx_j-p\mid\vv_{-i}\right]
 =\E\!\left[\left(1-\sum_j a_j\right)u\mid\vv_{-i}\right].
\end{equation}
The negative part on the right is bounded in magnitude by the stated correction. Average over rivals, sum over bidders and use that the expected assignment is a convex combination of feasible assignments. Every step remains valid on a reduced box with the indicated properties.
\end{proof}

The choice $R=0$ recovers welfare. A useful alternative moves weight away from types with little utility. In one dimension, setting $R=F-1$ away from the lower boundary would give the familiar virtual value. Our finite fields keep the lower boundary zero and allow a fall in the first interval. Negative divergence there is harmless by IR. In several dimensions the constraint on the \emph{sum} of slopes lets the search choose where to place this fall and which coordinates pay for it.

\begin{figure}[tb]
\centering
\begin{tikzpicture}[x=4.55cm,y=1.8cm,>=Stealth,font=\small]
 \begin{scope}
  \draw[->] (-.03,0)--(1.10,0) node[right] {$v$};
  \draw[->] (0,-.87)--(0,.29) node[above] {$R(v)$};
  \draw[densely dashed,black!40] (0,-.5)--(.5,-.5)--(.5,0);
  \draw[thick,teal!75!black] (0,0)--(.5,-.5)--(1,0);
  \foreach \x/\y in {0/0,.5/-.5,1/0}
   \fill[teal!75!black] (\x,\y) circle[radius=1.65pt];
  \node[above left=0pt] at (0,0) {$0$};
  \node[above] at (.5,0) {$1/2$};
  \node[above] at (1,0) {$1$};
  \node[left] at (0,-.5) {$-1/2$};
  \node[below] at (.5,-.5) {shared face};
 \end{scope}
 \begin{scope}[xshift=7.05cm,yshift=-1.35cm]
  \draw[->] (-.03,0)--(1.10,0) node[right] {$v$};
  \draw[->] (0,-.1)--(0,1.12) node[above] {$s(v)$};
  \draw[densely dashed,black!40] (0,1)--(1,1)--(1,0);
  \draw[very thick,teal!75!black] (0,0)--(.5,0)--(1,1);
  \foreach \x/\y in {0/0,.5/0,1/1}
   \fill[teal!75!black] (\x,\y) circle[radius=1.65pt];
  \node[below] at (0,0) {$0$};
  \node[below] at (.5,0) {$1/2$};
  \node[below] at (1,0) {$1$};
  \node[left] at (0,1) {$1$};
  \node[above] at (.26,.02) {$s=0$};
  \node[above left=-1pt] at (.78,.56) {$s=2v-1$};
 \end{scope}
\end{tikzpicture}
\caption{A certificate on two intervals for a uniform value. The common face fixes the adjustment on both sides. Its slopes are $-1$ and $1$, so the positive excess in \eqref{eq:bound} vanishes. The induced score is zero up to the reserve and increases linearly above it.}\label{fig:one}
\end{figure}
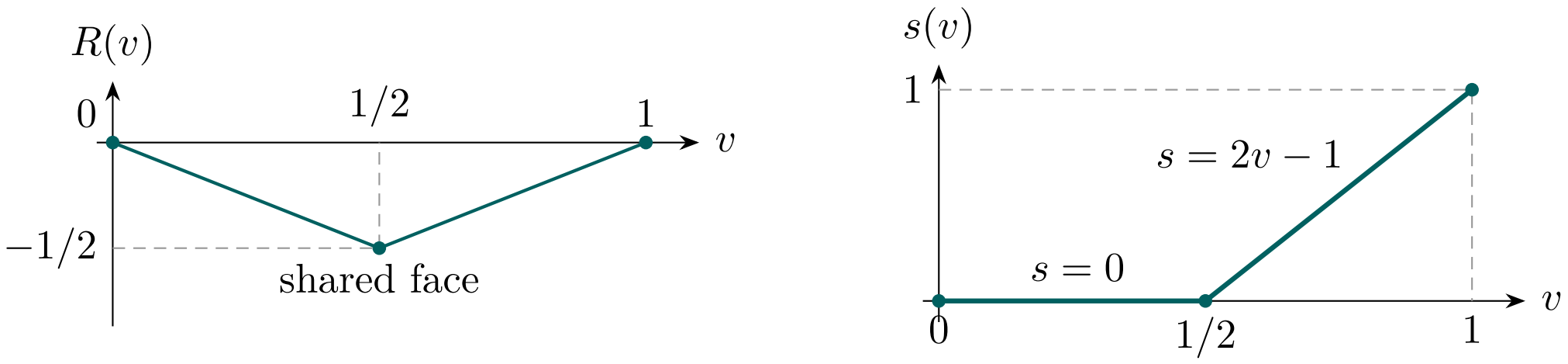
\paragraph{A one-item check.}
For two uniform bidders with one good, put $R(0)=R(1)=0$ and $R(1/2)=-1/2$, as in \cref{fig:one}. The score is $(2v-1)_+$. Its CDF on $[0,1]$ is $(1+t)/2$. Thus the bound equals $\int_0^1[1-((1+t)/2)^2]\dx t=5/12$. A second-price auction with reserve $1/2$ attains this value. It maximizes the score pointwise and its utility is zero wherever the coefficient of utility in \eqref{eq:balance} is positive.

\subsection{Evaluating additive scores without enumerating profiles}\label{sec:additive}
For additive bidders the maximum in \eqref{eq:bound} is $\sum_j\max(0,s_{1j},\ldots,s_{nj})$. Let $\sigma_i$ list the coarse intervals containing bidder $i$'s values. Each field for $i$ uses only $\sigma_{-i}$ to describe the competition. Condition on $\sigma=(\sigma_1,\ldots,\sigma_n)$. They restrict each bidder to a separate event. Hence bidders are still independent and the rival inputs of their score functions are fixed. With $G_{ij|\sigma}$ the conditional distribution function of the score on item $j$,
\begin{equation}\label{eq:product}
 \E[\max(0,s_{1j},\ldots,s_{nj})\mid\sigma]
 =\int_0^\infty\left(1-\prod_i G_{ij|\sigma}(t)\right)\dx t.
\end{equation}
This identity uses no independence between the scores of two items for one bidder. The expectation of the correction in \eqref{eq:bound} is a sum over own cells and rival signals.

\paragraph{Computation.}
With $L$ own intervals and $K$ rival intervals per coordinate, we can form the distributions for each of $K^{nm}$ signal profiles separately. For balanced nested grids each profile requires at most $n\lceil L/K\rceil^m$ own cells per item before refinement. With $q$ score atoms per cell and $D=nq\lceil L/K\rceil^m$, sorting and merging these lists takes $O(D\log D)$ operations per item and profile. In particular, for fixed $K$ the fine-grid exponent is $m$ instead of $nm$. This count concerns the score merge, excludes optimization, and gives no polynomial guarantee in $m$.

We reduce storage further for identically distributed goods. In one representation the signal on the target item has $K^{n-1}$ possibilities. Each other item has $L K^{n-1}$ possible tuples of an own interval and rival intervals. A line is specified by the target signal and the multiset of the other tuples. With shared fields under cyclic relabeling of bidders the number of lines is
\[
 K^{n-1}\binom{L K^{n-1}+m-2}{m-1}.
\]
Each line has $L-1$ free faces. Sharing parameters restricts only the search for certificates. The auctions covered by the bound need not obey a symmetry restriction.

\subsection{From continuous scores to finite sums}\label{sec:nodes}
A score at the mean type need not dominate the rest of its cell. We use the following construction before merging scores. On a physical subinterval of length $\Delta$, let $t\in[0,1]$ be its rescaled coordinate and $b_{k,d}(t)=\binom{d}{k}t^k(1-t)^{d-k}$. Write
\[
 v_jf_j(v_j)+R_j=\sum_{k=0}^d A_k b_{k,d}(t),
 \qquad f_j(v_j)=\sum_{k=0}^d B_k b_{k,d}(t).
\]
We require $B_k\ge0$ and $A_k=0$ whenever $B_k=0$. Piecewise constant densities use $d=1$ after splitting at each jump. The density $2(1-v_j)$ uses $d=2$. The unit-demand reduction below gives higher degrees.

\begin{lemma}[Finite scores and monotone allocation]\label[lemma]{lem:nodes}
Replace a score by the atoms $A_k/B_k$ of unconditional subinterval mass $\Delta B_k/(d+1)$, omitting zero coefficients. Evaluating the feasible maximum with these atoms gives an upper bound. For additive bidders, on a line within a fixed own signal interval, adjacent out-of-order scores may first be replaced by their weighted average.
\end{lemma}

\begin{proof}
At the report $v_j$ choose index $k$ with probability $B_k b_{k,d}(t)/f_j(v_j)$. The conditional mean of the atom is $s_j$. Multiplication by the original density and integration give its stated mass since $\int_0^1 b_{k,d}(t)\dx t=1/(d+1)$. Indices can be drawn independently conditional on the reports. The expected score of the original allocation is unchanged. Maximizing over feasible allocations after drawing the indices can only increase it.

For pooling, first keep the original allocation. Fix all other coordinates and rival reports. By adding the two inequalities \eqref{eq:dsic} in opposite directions, $x_j$ is nondecreasing in $v_j$. Conditional on $k$, the rescaled value has density $(d+1)b_{k,d}$, the density of the $(k+1)$st smallest of $d+1$ independent uniforms. Coupling by the same uniforms orders the values. Successive subintervals are ordered by support. Thus the conditional allocation means $x_1,x_2$ of consecutive blocks satisfy $x_1\le x_2$, even after earlier merges. For weights $w_1,w_2$ and scores $s_1>s_2$, replacement by the weighted average increases the score integral by
\[
 \frac{w_1w_2}{w_1+w_2}(s_1-s_2)(x_2-x_1)\ge0.
\]
After any sequence of such operations we can maximize pointwise. Upward rounding of scores is valid because all allocation probabilities are nonnegative.
\end{proof}

Thus one can use \eqref{eq:product} with the resulting finite lists. If $t_1<\cdots<t_r$ are all distinct positive scores, the integral is
$\sum_{\ell=1}^r t_\ell\big[\prod_iG_{ij|\sigma}(t_\ell)-\prod_iG_{ij|\sigma}(t_\ell^-)\big]$.
Only the evaluation resolution changes when we subdivide a fixed field. In \cref{app:add} we also use the threshold structure of the allocation across signal boundaries.

\paragraph{Verification procedure.}
Fix the faces and grid before evaluating the following quantities.
\begin{enumerate}
 \item Check the shared and outer faces. For each bidder and rival signal, weight the positive slope excess in \eqref{eq:bound} by the corresponding cell and signal probabilities. Call the resulting total correction $\Delta_{\rm bal}$, including the factors $H_i$.
 \item For every coarse profile $\sigma$ and item $j$, form a list of atoms for each bidder. On each of her own lines within the signal, append atoms in coordinate order and merge the last two blocks while their means are decreasing. A merge removes one block, so the number of merges is at most the list length.
 \item Merge the bidders' sorted score distributions and compute the expected maximum $M_{j,\sigma}$ by the preceding CDF formula. Return
 $\Delta_{\rm bal}+\sum_{\sigma}\Prob(\sigma)\sum_j M_{j,\sigma}$.
\end{enumerate}
The parameters can be chosen by minimizing a fast approximation to this calculation. We use gradients of smoothed maxima during search. Verification repeats the calculation with one-sided arithmetic and does not use the approximate objective. \Cref{app:faces} describes the search space and the additional two-good refinements.

\subsection{A reduction for unit demand}\label{sec:ud}
Fix all rivals. Let $S$ be the set of their favorite items, $p=|S|$ and $h=m-p>0$. Keep the $p$ values on $S$ and $y=\max_{j\notin S}v_j$. Conditional on the maximizing index outside $S$ and the ratios $r_j=v_j/y$ there, the retained coordinates remain independent uniforms on $S$ and an independent maximum with CDF $y^h$. Indeed, conditional on the maximizing index and value, all remaining outside values are independent uniforms on $[0,y]$. Ties and $y=0$ have probability zero. Fixing the ratios extends the reduced report map to $y=0$.

The reduced allocation has the original probabilities on $S$ and $b=\sum_{j\notin S}r_jx_j$ on the maximum coordinate. Their sum is at most one. Deviations with the same ratios prove \eqref{eq:dsic} on this box and the payment is unchanged. Apply \cref{thm:bound} on every slice. In our implementation the fields ignore the ratios. The numbers of retained coordinates are two and at most three for two and three bidders, respectively.

Let $M_i$ be the maximum of zero and the reduced scores of bidder $i$. If her favorite $j$ is shared, write $M_i^{-j}$ for this maximum with $j$ excluded and let $D_i=M_i-M_i^{-j}$. The favorite is defined by the original bids, even when a different item has the highest score. For each group $C_j$ of bidders with the same favorite $j$ we may subtract
\begin{equation}\label{eq:loss}
 \sum_{i\in C_j}D_i-\max_{i\in C_j}D_i
\end{equation}
from $\sum_i M_i$ when $|C_j|\ge2$. In fact bidder $i$ contributes at most $M_i-D_i+x_{ij}D_i$ and $\sum_{i\in C_j}x_{ij}\le1$. Ignoring further conflicts enlarges the feasible set. This deduction also holds with the finite scores of \cref{lem:nodes} before taking expectations. \Cref{app:ud} computes it using survival functions and explains how to keep information about the strength of the competing bids.

\section{Feasible auctions and lower endpoints}\label{sec:lower}

An upper certificate does not itself supply an auction. We use the following constructions to put a lower endpoint on the same optimum. Maximizing over valid lower endpoints preserves validity, subject to the joint coverage accounting in \cref{app:low}.

\paragraph{Affine maximizers.}
Fix a finite list of feasible allocation lotteries $A$ with offsets $b_A$. The list contains the zero allocation with offset zero. Write
\[
 H(\vv)=\max_A\left\{\sum_i\vv_i\cdot A_i+b_A\right\},
 \qquad H_{-i}=H(0,\vv_{-i}).
\]
Select a maximizer $A^*$ with fixed tie breaking and charge
$p_i=H_{-i}-H(\vv)+\vv_i\cdot A_i^*$.
Under any report, the bidder's utility equals the chosen objective evaluated with her true value, less $H_{-i}$. Truth therefore maximizes utility. Since goods have nonnegative values, $H\ge H_{-i}$, giving IR. Since $A^*$ remains available after setting her report to zero, $p_i\ge0$. The total payment is
\begin{equation}\label{eq:pivot}
 \sum_i p_i=\sum_i H_{-i}-(n-1)H-b_{A^*}.
\end{equation}
For additive bidders many offsets depend only on the sorted list of positive bundle sizes. For unit demand we use matchings with offset $-r$ per sale. \Cref{app:matching} gives exact welfare and pivot revenue for these matchings. For three bidders, we also allow a fee on all nonempty purchases that depends on rival bids. A bidder may decline the offer and leave her item unsold. The fee rule and its exact revenue are derived in \cref{app:fee}.

\paragraph{Two additive goods.}
We also construct prices using the strongest competing bids. This follows the conditional-menu approach of \citet{atashbar2026dsic}. For bidder $i$, let $T_j=\max_{k\ne i}v_{kj}$, $Z=\max_{k\ne i}(v_{k1}+v_{k2})$ and $t=\max(T_1,T_2)$. Fix $c,q>0$, $d=c+q$ and functions $G$ and $a$. The bundle costs $C$ and a single good $j$ costs $P_j$, where $k$ denotes the other good.
\begin{align}
 C&=\max\{Z,t+c,T_1+T_2-q,G(t)\},\label{eq:pack}\\
 P_j&=\begin{cases}
 C-T_k+q,&T_k>d,\\
 \max\{a(C),T_j,Z-c\},&T_k\le d .
 \end{cases}\label{eq:single}
\end{align}
Zero utility is resolved in favor of the free outside option. Among strictly profitable utility maximizers any fixed tie rule suffices.

\begin{proposition}\label{prop:menus}
The individual choices at prices \eqref{eq:pack}--\eqref{eq:single} form a feasible DSIC and IR auction for any number of bidders at least two.
\end{proposition}

\begin{proof}
Every single price is at least the largest rival bid on that good, and $C\ge Z$. Two singleton buyers therefore cannot conflict and two buyers cannot both buy the bundle, by strict positive surplus. Suppose bidder $i$ buys the bundle and bidder $k$ buys item 1 with value $w$. Write $T$ for the maximum rival value of item 2 seen by $k$.

If $T\le d$, then $w>P_{k1}\ge v_{i1}+v_{i2}-c$. This contradicts $v_{i1}+v_{i2}>C_i\ge w+c$. If $T>d$, then $w>C_k-T+q\ge c+q=d$. The item 1 maximum facing $i$ is $w$ since $k$ pays at least every rival's bid on item 1. Comparing the bundle with item 2 alone gives $v_{i1}\ge C_i-P_{i2}=w-q$. If $T=v_{i2}$, then $C_k\ge v_{i1}+v_{i2}$ implies $w>v_{i1}+q$, a contradiction. Otherwise a third bidder supplies $T$, giving $C_i\ge w+T-q>C_k\ge v_{i1}+v_{i2}$, again impossible. Exchanging the item names covers the last case. Feasibility lets us honor each individual menu choice. Independence of own report and the free outside option then imply DSIC and IR.
\end{proof}

\paragraph{Two unit-demand bidders.}
Let $s(d)>0$ be a continuous piecewise affine price on $[0,d_{\max}]$ such that $z(d)=s(d)+d$ increases strictly and $z(d_{\max})\ge1$. For highest and second-highest values $T,Y$, define priority
\[
 D=\begin{cases}
 0,&T\le z(0),\\
 \min\{T-Y,z^{-1}(T)\},&T>z(0).
 \end{cases}
\]
A bidder facing rival priority $d$ pays $z(d)$ for the rival's favorite and $s(d)$ for any other good. At distinct favorites both can choose their respective favorites or opt out. At a common favorite the bidder strictly prefers that item to \emph{all} alternatives, including no purchase, exactly when $D>d$. Both bidders cannot satisfy this inequality. Award the item to a strict demander if one exists, and otherwise choose compatible maximizing options. With positive equal priorities each can forgo the shared item. If both priorities are zero, any bidder with strictly positive surplus has at least two equally good items, so distinct choices exist. Fixed tie breaking between compatible choices completes the rule. Each bidder always receives a utility maximizer at prices independent of her own report, proving DSIC and IR.

\paragraph{Evaluation.}
The two-good menus, the matching auctions, and several higher-dimensional affine maximizers admit deterministic integration. For a larger menu we can alternatively certify a lower confidence endpoint by evaluating payments on independent random boxes. The mechanism remains exactly DSIC under either evaluation procedure. Only the inference about its expected revenue changes.

\section{Experiments}\label{sec:experiments}
\subsection{Settings and metrics}
A subscript $n,m$ denotes $n$ bidders and $m$ items. Coordinates are independent within and across bidders. We consider {four}{} additive families and one unit-demand family.
\begin{itemize}
\item $\U_{n,m}$ uses independent uniform values on $[0,1]$.
\item $\B_{n,m}$ uses density $2(1-v)$ on $[0,1]$, the $\mathrm{Beta}(1,2)$ law.
{\item $\B^{1/2,1/2}_{n,m}$ uses the arcsine law $\mathrm{Beta}(1/2,1/2)$ with quantile function $v(q)=\sin^2(\pi q/2)$.}
\item $\Irr_{n,m}$ uses the irregular mixture $\tfrac34\,\mathrm{Unif}[0,\tfrac38]+\tfrac14\,\mathrm{Unif}[\tfrac38,1]$. Its density is $2$ on $[0,3/8]$ and $2/5$ on $(3/8,1]$.
\item $\UD_{n,m}$ uses uniform values on $[0,1]$ and the value of a set is its highest item value.
\end{itemize}
For endpoints $0<L_{\rm rev}\le U_{\rm rev}\le W$ and $L_{\rm rev}<W$, report
\begin{align}
 \mathrm{Gap}&=100\ln(U_{\rm rev}/L_{\rm rev})\%,\label{eq:gap}\\
 \mathrm{Improve}&=100\left(1-\frac{\ln(U_{\rm rev}/L_{\rm rev})}{\ln(W/L_{\rm rev})}\right)\% .\label{eq:improve}
\end{align}
Improve measures the share of the initial log interval from the feasible revenue to expected social surplus removed by the certificate. We average the percentages with equal weight per setting. For additive bidders with common marginal $F$ and upper endpoint $b$, we evaluate $W=m\int_0^b [1-F(v)^n]\dx v$. Unit-demand welfare uses \eqref{eq:h3} or \eqref{eq:h2} at reserve zero.
\begin{table}[t]
\centering\small
\caption{Revenue intervals and efficient welfare. A dagger marks a lower confidence endpoint. Every upper endpoint is deterministic. Lower endpoints are rounded down and upper endpoints up. Percentages use the unrounded values.}\label{tab:main}
\begin{tabular}{@{}lrrrrr@{}}\toprule
Setting & Lower & Upper & Welfare & Gap (\%) & Improve (\%)\\\midrule
$\mathrm{U}_{2,2}$ & 0.877345 & 0.877693 & 1.333333 & 0.04 & 99.91\\
$\mathrm{U}_{3,2}$ & 1.092260 & 1.095905 & 1.500000 & 0.33 & 98.95\\
$\mathrm{U}_{3,3}$ & 1.666555 & 1.683216 & 2.250000 & 0.99 & 96.69\\
$\mathrm{U}_{2,5}$ & 2.360397 & 2.390256 & 3.333333 & 1.26 & 96.36\\
$\mathrm{U}_{3,5}$ & 2.853849\rlap{$^{\dagger}$} & 2.919992 & 3.750000 & 2.29 & 91.61\\
\addlinespace[3pt]
$\mathrm{B}_{2,2}$ & 0.551243 & 0.551419 & 0.933333 & 0.03 & 99.94\\
$\mathrm{B}_{3,2}$ & 0.708546 & 0.709786 & 1.085714 & 0.17 & 99.59\\
$\mathrm{B}_{2,5}$ & 1.521663\rlap{$^{\dagger}$} & 1.535396 & 2.333333 & 0.90 & 97.90\\
$\mathrm{B}_{3,5}$ & 1.894402\rlap{$^{\dagger}$} & 1.930122 & 2.714286 & 1.87 & 94.81\\
\addlinespace[3pt]
$\mathrm{I}_{3,2}$ & 0.626245 & 0.637619 & 1.066406 & 1.80 & 96.62\\
$\mathrm{I}_{3,5}$ & 1.739931\rlap{$^{\dagger}$} & 1.788538 & 2.666016 & 2.76 & 93.54\\
\addlinespace[3pt]
$\mathrm{UD}_{2,5}$ & 1.143605 & 1.146072 & 1.648485 & 0.22 & 99.41\\
$\mathrm{UD}_{2,10}$ & 1.422545 & 1.423873 & 1.813420 & 0.09 & 99.62\\
$\mathrm{UD}_{3,5}$ & 1.677627 & 1.703863 & 2.438324 & 1.55 & 95.85\\
$\mathrm{UD}_{3,10}$ & 2.120598 & 2.133613 & 2.712228 & 0.61 & 97.51\\
\midrule Mean & & & & 0.99 & 97.22\\\bottomrule
\end{tabular}
\end{table}

\subsection{Revenue intervals}
\Cref{tab:main} reports the tightest verified upper endpoint and the largest available lower endpoint from our constructions, with one external mechanism value. For $\U_{2,2}$ we use the lower end of the revenue enclosure in \citet[Theorem~1]{sun2026randomizedmenumechanismtwobidder}, $0.87734522167395187149$. That enclosure concerns the specified mechanism. The upper endpoint in our table bounds the entire DSIC class.

The mean gap across the fifteen settings {in \cref{tab:main}} is $\MeanGap\%$. The gap is below $1\%$ in \WithinOne{} settings and below $0.1\%$ in \WithinTenth{}. The widest interval {in that table} is on \Worst{} with a gap of $\WorstGap\%$. The two three-bidder unit-demand gaps are $\FiveGap\%$ with five goods and {$\TenGap\%$}{} with ten goods. The latter calculation retains at most three coordinates per bidder. Its reduction discards conflicts on goods other than shared favorites. The table alone cannot separate the cost of that relaxation from the possible suboptimality of the feasible auction.

\begin{table}[t]\centering\small
\caption{Lower endpoints for the five additive settings with holdout evaluations. The last column uses only the deterministic lower endpoint.}\label{tab:hold}
\begin{tabular}{@{}lrrrrr@{}}\toprule
Setting & Deterministic & Box mean & Deduction & Confidence & Det.\ gap (\%)\\\midrule
$\mathrm{U}_{2,5}$ & 2.360397 & 2.360309 & 0.000622 & 2.359687 & 1.26\\
$\mathrm{U}_{3,5}$ & 2.841538 & 2.854387 & 0.000538 & 2.853849 & 2.72\\
$\mathrm{B}_{2,5}$ & 1.520846 & 1.522144 & 0.000481 & 1.521663 & 0.95\\
$\mathrm{B}_{3,5}$ & 1.755561 & 1.894850 & 0.000448 & 1.894402 & 9.48\\
$\mathrm{I}_{3,5}$ & 1.549349 & 1.740442 & 0.000510 & 1.739931 & 14.36\\
\bottomrule\end{tabular}\end{table}

\subsection{Sensitivity to the lower endpoint}
All upper endpoints use finite deterministic inequalities. {We first examine the lower endpoints in \cref{tab:main}.} \Cref{tab:hold} separates deterministic lower endpoints from five independent holdout evaluations. For each setting we fixed a menu before drawing the evaluation boxes. The five one-sided statements hold jointly with failure probability at most $10e^{-30}$ under independent sampling, as proved in \cref{app:confidence}. The selected endpoint improves in four settings. For $\U_{2,5}$ the direct integral gives the stronger guarantee. For $\B_{3,5}$ and $\Irr_{3,5}$ the deterministic alternatives sell two pairs and one singleton separately. The difference between the two columns reflects both a change of mechanism and a change of evaluation method.

{
\subsection{Ten items with additive values}\label{sec:ten}
\begin{table}[tbp]\centering\small
\caption{Three additive bidders and ten items. The lower column gives a one-sided confidence bound. The upper column gives a deterministic bound. Rounding follows \cref{tab:main}.}\label{tab:ten}
\begin{tabular}{@{}lrrrrr@{}}\toprule
Setting & Lower & Upper & Welfare & Gap (\%) & Improve (\%)\\\midrule
$\U_{3,10}$ & 5.941481 & 6.140867 & 7.500000 & 3.30 & 85.83\\
$\B_{3,10}$ & 3.995738 & 4.122430 & 5.428571 & 3.12 & 89.81\\
$\B^{1/2,1/2}_{3,10}$ & 6.264154 & 6.486624 & 8.039636 & 3.49 & 86.01\\
$\Irr_{3,10}$ & 3.716943 & 3.884665 & 5.332031 & 4.41 & 87.77\\
\bottomrule\end{tabular}\end{table}

With three bidders and ten items, even two intervals per coordinate would give $2^{30}$ profiles. For each good we let the field depend on whether at least one rival bid reaches a threshold. To evaluate that field we condition on the full pattern of bids above the threshold and group the other nine goods by their patterns. This leaves $16{,}736$ distinct triples of score distributions per target good. \Cref{app:ten} gives the counting argument and the verification procedure.

The four gaps in \cref{tab:ten} average {$\AddTenGap\%$}{}. Their upper endpoints cover all randomized DSIC auctions satisfying \eqref{eq:ir}. The lower endpoints come from affine maximizers with costs that depend on how many items each bidder receives. Each menu was fixed before evaluation on $2^{25}$ fresh profiles. Under independent sampling, the probability that any reported lower confidence bound in either revenue table fails is at most $10e^{-30}+8e^{-36}<10^{-12}$.

Across all nineteen settings in \cref{tab:main,tab:ten}, the mean gap is {$\AllGap\%$}{} and the certificates eliminate {$\AllImprove\%$}{} of the log interval to welfare on average. Using only deterministic lower endpoints raises the mean gap to {$\AllDetGap\%$}{}.
}

\subsection{Sensitivity to rival information}
On $\U_{3,2}$, at 32 own intervals per axis, a field with eight rival intervals per axis gives $1.097106$ as an upper bound. After refining the rival partition to 16 intervals and refitting, the verified bound is $1.095909$. The threshold deduction of \cref{app:threshold} reduces it to $1.095905$. The first step changes the fitted field and raises the number of integration subdivisions from 32 to 48. The last step holds both fixed and saves about $4.53\cdot 10^{-6}$. These are changes to a certificate for the same continuous auction problem.

{
\subsection{Sensitivity to grid placement}\label{sec:grid-study}
\begin{table}[tbp]\centering\footnotesize\setlength{\tabcolsep}{4pt}
\caption{Verified upper bounds for three additive bidders and ten goods, rounded up. All grids have six intervals per axis. Each entry uses a separate fit. The last two columns give the relative interval masses in the first two runs.}\label{tab:gridstudy}
\begin{tabular}{@{}lrrrrcc@{}}\toprule
Law & Reference & Shifted & Fixed cut & $v^{2/3}f(v)$ & Ref. masses & Shifted masses\\\midrule
$\U$ & 6.175635 & 6.146726 & 6.171231 & 6.143936 & $(1,1,1,1,1,1)$ & $(3,3,2,2,1,1)$\\
$\B$ & 4.131614 & 4.144245 & 4.142379 & 4.124625 & $(11,9,7,5,3,1)$ & $(24,9,7,5,3,1)$\\
$\B^{1/2,1/2}$ & 6.541512 & 6.492527 & 6.533257 & 6.492339 & $(8,4,3,3,4,8)$ & $(12,6,4,4,3,7)$\\
$\Irr$ & 3.909283 & 3.893594 & 3.913569 & 3.887318 & $(3,3,3,1,1,1)$ & $(5,4,3,2,1,1)$\\
\bottomrule\end{tabular}\end{table}

With ten goods, adding one interval per coordinate increases the number of free faces from $1{,}679{,}600$ at $L=6$ to $5{,}969{,}040$ at $L=7$. {We use seven intervals for the revenue bounds in \cref{tab:ten}. To isolate the effect of grid placement at a fixed search budget, we use six intervals throughout this comparison.}{} Each fit has a budget of 500 quasi-Newton iterations and 502 joint evaluations of the objective and gradient, including the line search. All entries use the same integration resolution. This comparison fixes the search budget per fit. Selecting among several fits takes additional work.

The reference grid is uniform in value for $\U$ and $\B$, approximately uniform for $\B^{1/2,1/2}$, and uniform on each side of the density jump for $\Irr$. The shifted grids allocate more intervals to high values for the first three laws and adjust spacing on each side of the jump for $\Irr$. Holding the index of the rival cutoff fixed can also move its value. The fixed-cut column uses another spacing that preserves this value.

A rule that adapts to the density $f$ chooses the edges $v_k$ by
\begin{equation}\label{eq:weighted-grid}
 \frac{\int_0^{v_k} v^\alpha f(v)\,dv}{\int_0^1 v^\alpha f(v)\,dv}
 =\frac{k}{L},\qquad k=0,\ldots,L .
\end{equation}
For $\alpha>0$, an interval near the top carries less probability under the original law than one near the bottom. Its length also depends on the density. We use $\alpha=(n-1)/3=2/3$ and check two other exponents in \cref{app:grid-study}. The weighting determines only the locations of the faces. We evaluate every certificate under the original distribution.

The default weighted grid reduces all four upper bounds, by $0.51\%$ for $\U$, $0.17\%$ for $\B$, $0.75\%$ for $\B^{1/2,1/2}$ and $0.56\%$ for $\Irr$. Hand-selected grids yield mixed results. For $\B$, shifting more intervals toward one raises the bound from $4.131614$ to $4.144245$. The weighted rule instead leaves a long final interval, $[0.70531,1]$ to five decimals, where the density falls to zero. Changing the spacing while fixing the cutoff value improves the bound for $\U$ and $\B^{1/2,1/2}$ but worsens it for $\B$ and $\Irr$.
}

\subsection{Verification cost}
In a paired timing experiment we merged repeated endpoint atoms before sorting. At fixed fields, one thread and three interleaved runs per mode, the ratios of median verification times without and with merging were $1.16$ for $\U_{3,5}$, $1.13$ for $\B_{3,5}$ and $1.34$ for $\Irr_{3,5}$. The rational upper endpoints agreed exactly in every pair. This measurement isolates the verification step on smaller grids specified in \cref{app:reproduce}. It does not measure search time.

\section{Conclusion}\label{sec:conclude}
Conditioning on rivals' reports makes a dominant-strategy requirement useful for computation. Coarse rival signals, continuous score envelopes and explicit conflict losses yield finite upper certificates that remain valid when numerical optimization stops early. Pairing them with feasible auctions quantifies the remaining uncertainty about optimal revenue. The largest deterministic intervals arise when exact integration limits the choice of a lower-bound mechanism. Extending that integration to larger menus and retaining more conflicts at low cost are two ways to narrow these intervals. Our evidence concerns the stated independent laws. Correlated values would require a separate argument for the conditional densities and score aggregation.

\begingroup
\small
\bibliographystyle{plainnat}
\bibliography{reference}

@article{myerson1981optimal, title={Optimal Auction Design}, volume={6}, ISSN={1526-5471}, url={http://dx.doi.org/10.1287/moor.6.1.58}, DOI={10.1287/moor.6.1.58}, number={1}, journal={Mathematics of Operations Research}, publisher={Institute for Operations Research and the Management Sciences (INFORMS)}, author={Myerson, Roger B.}, year={1981}, month=Feb, pages={58--73} }

@article{daskalakis2017strong, title={Strong Duality for a Multiple-Good Monopolist}, volume={85}, ISSN={0012-9682}, url={http://dx.doi.org/10.3982/ecta12618}, DOI={10.3982/ecta12618}, number={3}, journal={Econometrica}, publisher={The Econometric Society}, author={Daskalakis, Constantinos and Deckelbaum, Alan and Tzamos, Christos}, year={2017}, pages={735--767} }

@misc{jiang2026duality,
      title={Duality for Optimal Multi-Item, Multi-Bidder Auction Design: Revenue Certificates through Deep Learning},
      author={Yanchen Jiang and David C. Parkes and Tonghan Wang},
      year={2026},
      howpublished={arXiv preprint arXiv:2606.10112},
      eprint={2606.10112},
      archivePrefix={arXiv},
      primaryClass={cs.GT},
      url={https://arxiv.org/abs/2606.10112},
}

@inproceedings{yao2017dominant, series={EC ’17}, title={Dominant-Strategy versus {Bayesian} Multi-item Auctions: Maximum Revenue Determination and Comparison}, url={http://dx.doi.org/10.1145/3033274.3085120}, DOI={10.1145/3033274.3085120}, booktitle={Proceedings of the 2017 ACM Conference on Economics and Computation}, publisher={ACM}, author={Yao, Andrew Chi-Chih}, year={2017}, month=Jun, pages={3--20}, collection={EC ’17} }

@inproceedings{curry2023differentiable, series={IJCAI-2023}, title={Differentiable Economics for Randomized Affine Maximizer Auctions}, url={http://dx.doi.org/10.24963/ijcai.2023/293}, DOI={10.24963/ijcai.2023/293}, booktitle={Proceedings of the Thirty-Second International Joint Conference on Artificial Intelligence}, publisher={International Joint Conferences on Artificial Intelligence Organization}, author={Curry, Michael and Sandholm, Tuomas and Dickerson, John}, year={2023}, month=Aug, pages={2633--2641}, collection={IJCAI-2023} }

@misc{atashbar2026dsic,
  title={A Revenue-Optimal {DSIC} Auction for Two Bidders and Two Items with Independent Uniform Values: An Exact Limit Construction and Certified Revenue Bounds},
  author={Tohid Atashbar},
  howpublished={Hexagon preprint hexagon:2612.04693v3},
  year={2026},
  url={https://hexagonmath.org/2612.04693v3}
}

@misc{sun2026randomizedmenumechanismtwobidder,
      title={A Randomized Menu Mechanism for the Two-Bidder Two-Item Uniform Auction},
      author={Haoran Sun},
      year={2026},
      howpublished={arXiv preprint arXiv:2612.38988},
      eprint={2612.38988},
      archivePrefix={arXiv},
      primaryClass={cs.GT},
      url={https://arxiv.org/abs/2612.38988},
}

@inproceedings{cai2016duality, series={STOC ’16}, title={A duality based unified approach to Bayesian mechanism design}, url={http://dx.doi.org/10.1145/2897518.2897645}, DOI={10.1145/2897518.2897645}, booktitle={Proceedings of the forty-eighth annual ACM symposium on Theory of Computing}, publisher={ACM}, author={Cai, Yang and Devanur, Nikhil R. and Weinberg, S. Matthew}, year={2016}, month=jun, pages={926--939}, collection={STOC ’16} }

@article{rochet1987necessary, title={A necessary and sufficient condition for rationalizability in a quasi-linear context}, volume={16}, ISSN={0304-4068}, url={http://dx.doi.org/10.1016/0304-4068(87)90007-3}, DOI={10.1016/0304-4068(87)90007-3}, number={2}, journal={Journal of Mathematical Economics}, publisher={Elsevier BV}, author={Rochet, Jean-Charles}, year={1987}, month=Jan, pages={191--200} }

@misc{hexagon:2612.11091v1,
  title={Advancing Revenue Certificates for Auction Design},
  author={Yunxuan Ma},
  howpublished={Hexagon preprint hexagon:2612.11091v1},
  year={2026},
  url={https://hexagonmath.org/2612.11091v1}
}

@misc{atashbar2026general,
  title={A General Theory of Optimal Multi-Item Auctions: Virtual Values and Dominant Strategies for Any Number of Additive or Unit-Demand Bidders with General Value Densities},
  author={Tohid Atashbar},
  howpublished={Hexagon preprint hexagon:2612.05831v6},
  year={2026},
  url={https://hexagonmath.org/2612.05831v6}
}

@misc{yin2026optimalmultiitemauctionscost,
      title={Optimal Multi-Item Auctions and the Cost of Dominant Strategies},
      author={Zihang Yin},
      year={2026},
      howpublished={arXiv preprint arXiv:2612.20462},
      eprint={2612.20462},
      archivePrefix={arXiv},
      primaryClass={econ.TH},
      url={https://arxiv.org/abs/2612.20462},
}

@misc{kolesnikov2022beckmann,
      title={Beckmann's approach to multi-item multi-bidder auctions},
      author={Alexander V. Kolesnikov and Fedor Sandomirskiy and Aleh Tsyvinski and Alexander P. Zimin},
      year={2022},
      howpublished={arXiv preprint arXiv:2203.06837},
      eprint={2203.06837},
      archivePrefix={arXiv},
      primaryClass={econ.TH},
      url={https://arxiv.org/abs/2203.06837},
}

@misc{conitzer2002complexity,
      title={Complexity of Mechanism Design},
      author={Vincent Conitzer and Tuomas Sandholm},
      year={2002},
      howpublished={arXiv preprint arXiv:cs/0205075},
      eprint={cs/0205075},
      archivePrefix={arXiv},
      primaryClass={cs.GT},
      url={https://arxiv.org/abs/cs/0205075},
}

@inproceedings{sandholm2003automated, title={Automated Mechanism Design: A New Application Area for Search Algorithms}, ISBN={9783540451938}, ISSN={1611-3349}, url={http://dx.doi.org/10.1007/978-3-540-45193-8_2}, DOI={10.1007/978-3-540-45193-8_2}, booktitle={Principles and Practice of Constraint Programming -- CP 2003}, publisher={Springer Berlin Heidelberg}, author={Sandholm, Tuomas}, year={2003}, pages={19--36} }

@article{sandholm2015automated, title={Automated Design of Revenue-Maximizing Combinatorial Auctions}, volume={63}, ISSN={1526-5463}, url={http://dx.doi.org/10.1287/opre.2015.1398}, DOI={10.1287/opre.2015.1398}, number={5}, journal={Operations Research}, publisher={Institute for Operations Research and the Management Sciences (INFORMS)}, author={Sandholm, Tuomas and Likhodedov, Anton}, year={2015}, month=Oct, pages={1000--1025} }

@InProceedings{dutting2019optimal,
  title = 	 {Optimal Auctions through Deep Learning},
  author =       {Dütting, Paul and Feng, Zhe and Narasimhan, Harikrishna and Parkes, David and Ravindranath, Sai Srivatsa},
  booktitle = 	 {Proceedings of the 36th International Conference on Machine Learning},
  pages = 	 {1706--1715},
  year = 	 {2019},
  editor = 	 {Chaudhuri, Kamalika and Salakhutdinov, Ruslan},
  volume = 	 {97},
  series = 	 {Proceedings of Machine Learning Research},
  month = 	 {09--15 Jun},
  publisher =    {PMLR},
  url = 	 {https://proceedings.mlr.press/v97/duetting19a.html},
}

@article{dutting2024optimal, title={Optimal Auctions through Deep Learning: Advances in Differentiable Economics}, volume={71}, ISSN={1557-735X}, url={http://dx.doi.org/10.1145/3630749}, DOI={10.1145/3630749}, number={1}, journal={Journal of the ACM}, publisher={Association for Computing Machinery (ACM)}, author={Dütting, Paul and Feng, Zhe and Narasimhan, Harikrishna and Parkes, David C. and Ravindranath, Sai Srivatsa}, year={2024}, month=Feb, pages={1--53} }

@inproceedings{duan2023scalable,
 author = {Duan, Zhijian and Sun, Haoran and Chen, Yurong and Deng, Xiaotie},
 booktitle = {Advances in Neural Information Processing Systems},
 doi = {10.52202/075280-2449},
 editor = {A. Oh and T. Naumann and A. Globerson and K. Saenko and M. Hardt and S. Levine},
 pages = {56169--56185},
 publisher = {Curran Associates, Inc.},
 title = {A Scalable Neural Network for DSIC Affine Maximizer Auction Design},
 url = {https://proceedings.neurips.cc/paper_files/paper/2023/file/af31604708f3e44b4de9fdfa6dcaa9d1-Paper-Conference.pdf},
 volume = {36},
 year = {2023}
}

@inproceedings{ma2026learning, series={AAMAS}, title={Learning Truthful Mechanisms without Discretization}, url={http://dx.doi.org/10.65109/jtxl5273}, DOI={10.65109/jtxl5273}, booktitle={Proceedings of the 25th International Conference on Autonomous Agents and Multiagent Systems}, publisher={International Foundation for Autonomous Agents and Multiagent Systems}, author={Ma, Yunxuan and Wang, Steven (Siqiang) and Duan, Zhijian and Cheng, Yukun and Deng, Xiaotie}, collection={AAMAS}, year={2026}, pages={662--670} }

@inproceedings{daskalakis2012symmetries, series={EC ’12}, title={Symmetries and optimal multi-dimensional mechanism design}, url={http://dx.doi.org/10.1145/2229012.2229042}, DOI={10.1145/2229012.2229042}, booktitle={Proceedings of the 13th ACM Conference on Electronic Commerce}, publisher={ACM}, author={Daskalakis, Constantinos and Weinberg, Seth Matthew}, year={2012}, month=jun, pages={370--387}, collection={EC ’12} }

@article{border1991implementation, title={Implementation of Reduced Form Auctions: A Geometric Approach}, volume={59}, ISSN={0012-9682}, url={http://dx.doi.org/10.2307/2938181}, DOI={10.2307/2938181}, number={4}, journal={Econometrica}, publisher={JSTOR}, author={Border, Kim C.}, year={1991}, month=jul, pages={1175} }

@article{alaei2019efficient, title={Efficient Computation of Optimal Auctions via Reduced Forms}, volume={44}, ISSN={1526-5471}, url={http://dx.doi.org/10.1287/moor.2018.0958}, DOI={10.1287/moor.2018.0958}, number={3}, journal={Mathematics of Operations Research}, publisher={Institute for Operations Research and the Management Sciences (INFORMS)}, author={Alaei, Saeed and Fu, Hu and Haghpanah, Nima and Hartline, Jason and Malekian, Azarakhsh}, year={2019}, month=Aug, pages={1058--1086} }

@inproceedings{cai2012algorithmic, series={STOC'12}, title={An algorithmic characterization of multi-dimensional mechanisms}, url={http://dx.doi.org/10.1145/2213977.2214021}, DOI={10.1145/2213977.2214021}, booktitle={Proceedings of the forty-fourth annual ACM symposium on Theory of computing}, publisher={ACM}, author={Cai, Yang and Daskalakis, Constantinos and Weinberg, S. Matthew}, year={2012}, month=May, pages={459--478}, collection={STOC'12} }

@article{Byrd_1995, title={A Limited Memory Algorithm for Bound Constrained Optimization}, volume={16}, ISSN={1095-7197}, url={http://dx.doi.org/10.1137/0916069}, DOI={10.1137/0916069}, number={5}, journal={SIAM Journal on Scientific Computing}, publisher={Society for Industrial \& Applied Mathematics (SIAM)}, author={Byrd, Richard H. and Lu, Peihuang and Nocedal, Jorge and Zhu, Ciyou}, year={1995}, month=sep, pages={1190--1208} }

@article{Leeuw_2009, title={Isotone Optimization in {R}: Pool-Adjacent-Violators Algorithm ({PAVA}) and Active Set Methods}, volume={32}, ISSN={1548-7660}, url={http://dx.doi.org/10.18637/jss.v032.i05}, DOI={10.18637/jss.v032.i05}, number={5}, journal={Journal of Statistical Software}, publisher={Foundation for Open Access Statistic}, author={de Leeuw, Jan and Hornik, Kurt and Mair, Patrick}, year={2009} }

@article{Johansson_2017, title={{Arb}: Efficient Arbitrary-Precision Midpoint-Radius Interval Arithmetic}, volume={66}, ISSN={0018-9340}, url={http://dx.doi.org/10.1109/TC.2017.2690633}, DOI={10.1109/tc.2017.2690633}, number={8}, journal={IEEE Transactions on Computers}, publisher={Institute of Electrical and Electronics Engineers (IEEE)}, author={Johansson, Fredrik}, year={2017}, month=Aug, pages={1281--1292} }

@inproceedings{duan2026objective, title={Automated Deterministic Auction Design with Objective Decomposition}, url={http://dx.doi.org/10.1145/3774904.3792377}, DOI={10.1145/3774904.3792377}, booktitle={Proceedings of the ACM Web Conference 2026}, publisher={ACM}, author={Duan, Zhijian and Sun, Haoran and Xia, Yichong and Wang, Siqiang and Zhang, Zhilin and Yu, Chuan and Xu, Jian and Deng, Xiaotie}, year={2026}, month=Apr, pages={225--236} }

@inproceedings{ma2027learning,
title={Learning Revenue-Maximizing Auctions with {Neural Affine Maximizer}},
author={Yunxuan Ma and Wu Xin and Xiaotie Deng},
booktitle={Fifteenth International Conference on Learning Representations ({ICLR} 2027)},
year={2027},
url={https://openreview.net/forum?id=NLcwgsKnOj}
}

@inproceedings{wang2024gemnet, series={EC '24}, title={{GemNet}: Menu-Based, Strategy-Proof Multi-Bidder Auctions Through Deep Learning}, url={http://dx.doi.org/10.1145/3670865.3673454}, DOI={10.1145/3670865.3673454}, booktitle={Proceedings of the 25th ACM Conference on Economics and Computation}, publisher={ACM}, author={Wang, Tonghan and Jiang, Yanchen and Parkes, David C.}, year={2024}, month=jul, pages={1100--1100}, collection={EC '24} }
\endgroup
\clearpage
\appendix
\section{Related work}\label{app:related}

\paragraph{Incentives and duality.}
The one-dimensional revenue identity of \citet{myerson1981optimal} expresses expected payments through marginal allocation. In several dimensions, the convex representation of utility follows the incentive characterization of \citet{rochet1987necessary}. Dual approaches include the multiple-good monopolist problem of \citet{daskalakis2017strong} and the flow-based virtual values of \citet{cai2016duality}. Our calculation uses these ideas on each fixed-rival slice. This distinction matters because dominant-strategy and Bayesian revenue can differ even in small multi-item environments \citep{yao2017dominant}.

{
\paragraph{Interim allocations and symmetry.}
A reduced form records the allocation probability of a bidder conditional on her own report. Its feasibility requires a single allocation rule that implements all these probabilities. \citet{border1991implementation} characterizes this restriction for one item. For finite type spaces, \citet{cai2012algorithmic} and \citet{alaei2019efficient} use reduced forms to compute optimal mechanisms. In continuous Bayesian auctions, \citet{kolesnikov2022beckmann} formulate a transport problem in which a flow plays the role of ironed virtual values. The order of operations is different in \eqref{eq:product}. We first bound revenue by the best feasible assignment at the realized scores and then integrate this maximum conditional on rival signals. The conditional distributions in that equation describe scores, so no implementation theorem for interim allocations is needed.

\citet{daskalakis2012symmetries} exploit distributional symmetries in multidimensional mechanism design. In \cref{app:ten} we use symmetry twice. Sharing face variables across permutations restricts the family of bounds we search. Collecting permutations with identical conditional distributions in the final sum is exact.
}
{}

{
\paragraph{Automated mechanism design.}
Automated mechanism design takes the environment and the designer's objective as input and searches for rules satisfying incentive and feasibility constraints \citep{conitzer2002complexity,sandholm2003automated}. One can restrict this search to a family in which every parameter choice preserves truthfulness. \citet{sandholm2015automated} adjust the weights of bidders and the scores of allocations in combinatorial auctions. The count menus in \cref{app:ten} fix all bidder weights at one. Their offsets can depend jointly on the three bundle sizes. This distinction lets a menu attach different costs to selling four goods to one bidder and splitting them equally between two bidders.
}
{}

{
\paragraph{Differentiable economics.}
\citet{dutting2019optimal,dutting2024optimal} train allocation and payment networks using estimated gains from misreporting to penalize incentive violations. {A second approach optimizes within a family of truthful mechanisms. Affine maximizers choose a feasible allocation by maximizing a weighted sum of reported values plus an offset that depends on the allocation. This framework includes learned menus of lotteries \citep{curry2023differentiable} and allocation menus generated from bidder and item features \citep{duan2023scalable}. OD-VVCA \citep{duan2026objective} optimizes deterministic virtual valuations combinatorial auctions by separating the continuous and piecewise constant parts of the revenue objective. Neural Affine Maximizer \citep{ma2027learning} parameterizes the offset with a neural network over the outcome space, avoiding a prespecified finite menu. In our count menus the offset depends only on the numbers of goods assigned to the bidders.}{}

{A third approach learns the options and prices each bidder faces given the other reports. In a multi-bidder auction, the bidders' preferred options must also be feasible together. GemNet \citep{wang2024gemnet} penalizes incompatible choices during training and adjusts prices after training to enforce compatibility. \citet{ma2026learning} learn pricing rules over continuous outcome spaces.} An exact incentive guarantee and a revenue guarantee address different sources of error. In our experiments the pivot formula certifies incentives for every report. For a fixed menu, \cref{eq:confidence} separately accounts for both the variation of payments within a box and the uncertainty from sampling boxes.

\paragraph{Numerical search and verification.}
We use limited-memory quasi-Newton optimization \citep{Byrd_1995} to fit candidate fields. A fit need not reach a stationary point. The bound follows from a separate evaluation of the stored faces. On each line the merging step is the weighted pool-adjacent-violators algorithm from isotonic regression \citep{Leeuw_2009}. Here its validity follows from allocation monotonicity. Each merge increases the score integral of any admissible allocation or leaves it unchanged, as shown in \cref{lem:nodes}. For the arcsine quantile in \cref{app:ten} we use the interval arithmetic of Arb \citep{Johansson_2017} to enclose the coefficients before rounding in the direction needed for an upper bound.
}

\section{Verification for additive bidders}\label{app:add}

\subsection{Fields, numerical search and integer verification}\label{app:faces}
{This appendix describes the additive settings in \cref{tab:main}. The ten-item calculation in \cref{app:ten} uses the same fields with a different integration and rounding rule.} Use the same physical intervals for all items of an additive bidder. All supports are $[0,1]$. For the irregular law we split at $3/8$ before interpolating. Let the masses be $W_k/S$ with positive integers $W_k$ and $S=\sum_k W_k$. In the general construction a stored integer $h_k$ represents $R_k=h_k/10^{11}$. Inside interval $k$ the slope in \eqref{eq:score} is $S(h_{k+1}-h_k)/(10^{11} W_k)$. We compute the sum of slopes on each whole cell before taking its positive excess over one. The excess is weighted by the exact cell probability and the rival-signal probability. A verifier checks terminal zeros and counts the full probability mass.

One way to initialize the search is to pick a low interval union in each coordinate. Let $g_j$ be its indicator divided by its probability. For an ordering of the coordinates put
\[
 a_j=(1-g_j)\prod_{\ell\ \mathrm{before}\ j}g_\ell .
\]
Each slope integrates to zero on its line and the sum telescopes to $1-\prod_jg_j$. Integrating from the lower face produces a valid field. We may average the slopes over orders. Perturbations with zero line integrals and zero pointwise sum preserve this balance. In a weighted Euclidean representation they are linear constraints. To see one projection, let $P_j$ average over axis $j$, and $C$ subtract the component mean from a vector of slopes. On the range of $C$, set $A=C\,\mathrm{diag}(P_j)\,C$. If there are $d$ coordinates, the operator
\[
 \left[\prod_{r=1}^{d}\left(I-\frac{d}{r}A\right)\right] C
\]
projects onto the desired perturbations. The commuting averages decompose scalar functions into simultaneous eigenspaces with eigenvalues zero or one. On a space with $k$ ones, the centered vectors supported on the ones have eigenvalue one for $A$, and those supported on the zeros have eigenvalue zero. When $0<k<d$, the remaining centered direction, constant on each of the two groups, has eigenvalue $(d-k)/d$. This proves the formula because $\langle x,Ax\rangle=\sum_j\|P_jx_j\|^2$ for centered $x$.

We use quasi-Newton steps on approximate objectives. Quadrature, smoothing and early termination are permitted at this stage. The verification pass reads only the resulting integer data and the grid definition. In \cref{lem:nodes}, upward division to $10^{-10}$ is applied to the raw score and to any final pooled mean. Equal atoms on a line can be coalesced by adding weights, since both their contribution to an average and their point mass are unchanged. In the evaluation of \eqref{eq:product} we multiply integer cumulative masses before dividing by the common denominator. For wide products the code splits an integer $w$ into $10^{18}\lfloor w/10^{18}\rfloor+(w\bmod 10^{18})$ before multiplication by a price. This operation is exact.

\subsection{Strengthening the two-good calculation with three bidders}\label{app:threshold}
Fix an item and call its bidders 1, 2, 3. Fix bidder 1's other coordinate cell and the rival signals and other coordinate cells. Along the target coordinate, order the atoms of each rival within that rival's signal and divide them into $R$ equal-probability groups. Splitting an atom uses independent randomization. The node probabilities and conditional distributions of the bids at a node are independent of bidder 1's report. The rivals' \emph{scores} can still change with bidder 1's signal. Retain the ordered nodes of the original construction when implementing pooling, assigning the block mean to each merged node.

Divide each successive signal interval of bidder 1 into two equal-mass parts in node order. For a part $i$, write $\pi_i$ for the mass, $q_i$ for its score integral, and $[\ell_i,h_i]$ for a range containing the largest of zero and the two rival scores throughout their fixed pair of groups. For a fixed pair of rival nodes, conditional on all nontarget reports, bidder 1's mean allocation on the ordered own nodes is nondecreasing by the coupling in \cref{lem:nodes}. This sequence is a mixture of thresholds, by writing $x=\int_0^1\ind\{x\ge t\}\dx t$. The other bidders' contribution cannot exceed the best alternative score times $1-x$.

For a threshold that loses throughout part $i$, the loss relative to the unconstrained maximum is at least $A_i=(q_i-\pi_i h_i)_+$. For a threshold that wins throughout, the loss is at least $D_i=(\pi_i\ell_i-q_i)_+$. These follow by integrating the positive part of the difference in scores. At most one part is cut by the threshold. Discarding the nonnegative loss there gives the uniform deduction
\[
 \min_k\left\{\sum_{i<k}A_i+\sum_{i>k}D_i\right\}.
\]
The first and last choices also cover thresholds outside the range. The minimum is evaluated by prefix and suffix sums. Averaging over the conditioning variables and groups yields a deduction from \eqref{eq:product} only once per item. We keep the full correction in \eqref{eq:bound}.

\subsection{Two bidders and two goods}\label{app:two}
This specialization uses a square grid of side $N$ and one field per rival cell. Write $Q_i=\sum_{k<i}W_k$ with zero-based indices. On the face at $i>0$ of the first axis, in transverse interval $j$, take the base flux
\[
 \frac{(Q_i-S)(W_j+S\ind\{j=0\})}{2SW_j}.
\]
The face at zero is zero. Exchange axes for the other base flux. Their divergence is $1-\ind\{i=j=0\}/\Prob(\text{origin cell})$, by differencing the two factors. Add $(h_{i,j+1}-h_{ij})/(2KSW_j)$ to the first flux and $-(h_{i+1,j}-h_{ij})/(2KSW_i)$ to the second, with $h$ zero on the perimeter and $K=2^{32}$. The mixed differences cancel in the divergence.

For the uniform case we also use convexity across translated cells. Let $B$ and $B+\delta$ be equal boxes at fixed rival reports. The integral over $B$ of
\[
 u(v+\delta)-u(v)-\delta\cdot x(v)
\]
is nonnegative. A nonnegative multiple can be added to the score integral. To implement the first difference, send a constant amount through a path of adjacent boxes from $B$ to $B+\delta$, first horizontally and then vertically. For adjacent boxes of side $h$ this uses a flux rising linearly from zero to $h$ on the first box and falling to zero on the second, with sign reversed for a backward step. Its derivative is $+1$ in the source and $-1$ in the destination. Integration by parts gives the difference of the two utility integrals. Intermediate boxes cancel. Subtract $\delta$ times the same multiplier from the score on $B$ to obtain the displayed expression. This last term is a direct score shift and is not differentiated. The extra weights are checked for nonnegativity and in-domain destinations.

\paragraph{An affine envelope in the conditional quantile.}
Inside an own interval let $t$ be the conditional CDF, $M$ the mean score, and $D\ge0$ an upper bound on every difference of upper-tail and lower-tail conditional mean scores. Replace the score by $M+D(2t-1)$. For a split at $z$ the original integral above $z$ equals $(1-z)M$ plus $z(1-z)$ times the difference of means. The new integral attains this expression with $D$. Thus every nondecreasing allocation has weakly larger score integral, by its threshold decomposition. Increasing either $M$ or $D$ preserves that domination. For uniform intervals take the positive part of half the endpoint difference for $D$.

For $f(v)=2(1-v)$ put $h=N(1-v)\in[r-1,r]$, $r=N-i$, $w=2r-1$. For face values $l,u$, substitution in \eqref{eq:score} gives $s=1+A/h-Bh$ with
\[
 A=\tfrac N2\big(l+r^2(u-l)/w\big),\qquad B=1/N+N(u-l)/(2w).
\]
Integrating against $2h/w$ gives $M=1+2A/w-2B(3r^2-3r+1)/(3w)$. At a split $h=z$, the difference in means is
\[
 \frac{2[A+B\{r(r-1)+wz\}/3]}{(r-1+z)(r+z)}.
\]
Indeed the conditional expectation of $1/h$ on $[a,b]$ is $2/(a+b)$ and that of $h$ is $2(a^2+ab+b^2)/(3(a+b))$. The maximum of zero and the quadratic Bernstein coefficient ratios bounds this fraction. When $r=1$, $A=0$ by the terminal face condition and the zero denominator coefficient is omitted with its zero numerator. We round $M,D$ up to multiples of $10^{-9}$.

\paragraph{Coupling the intervals.}
For any two intervals $i<j$ on one line we may subtract $\lambda W_j$ from the first score and add $\lambda W_i$ to the second for any $\lambda\ge0$. The integral gain is proportional to $\lambda W_iW_j(\bar x_j-\bar x_i)\ge0$, where $\bar x$ denotes conditional allocation. These shifts can be chosen in alternating passes over both bidders. Afterward fix the two transverse cells and bidder 2's target cell. For a given rival quantile, allow bidder 1 any threshold and give the alternative its nonnegative score wherever bidder 1 loses. Across an interval of bidder 1 let $[a,b]$ be her affine score range and $z$ the alternative score. The best split \emph{within} this interval contributes its mass times
\[
 \max\{(a+b)/2,z\}+
 \begin{cases}
 \min(z-a,b-z)^2/(2(b-a)),&a<z<b,\\
 0,&\text{otherwise}.
 \end{cases}
\]
This follows by integrating the larger of the two scores. Scanning the possible split intervals and adding the forced contributions on both sides gives the best threshold. Its value is convex in the rival quantile because each fixed threshold integrates maxima of zero and affine functions on the losing part. A composite trapezoid rule therefore bounds the integral above. A second bound ignores thresholds and integrates the pointwise maximum by the product of two uniform CDFs. We take the smaller bound only on groups where both calculations cover the same score integral, preserving all shifts spanning that group.

\section{Verification for unit demand}\label{app:ud}

\subsection{Competition for a favorite}
Use $N$ equal physical intervals per retained coordinate. Let a bidder's favorite be $J$, and let $a$ be a class computed from the interval indices of the two largest values. Reserve class zero for tied indices. By permutation symmetry, $J$ is uniform and independent of $a$. Write $\pi_a=\Prob(\text{class }a)$. For top interval $i$ strictly above second interval $j$, the probability is
\begin{equation}\label{eq:rankmass}
 \frac{m\big((j+1)^{m-1}-j^{m-1}\big)}{N^m}.
\end{equation}
To obtain it, choose the favorite's index, restrict its value to interval $i$, and put the maximum of the remaining $m-1$ values in interval $j$. Mass left after all strict pairs is assigned to class zero. The exact class map is in \cref{app:reproduce}.

In each of the next calculations let $M$ be the largest nonnegative score after drawing the atoms, and for a specified favorite $j$ let $D$ denote its score advantage as defined in \cref{sec:ud}. Set $D=0$ on any ambiguous event omitted from the deduction. The resulting deduction can only decrease. This step is performed \emph{after} computing both terms of the feasible maximum with the same rounded scores. The conditional probabilities below refer to independent type and node draws across bidders, with rival labels fixed as inputs of the fields. They include the probability of the bidder's own class when that class appears in the event.

\paragraph{Two bidders.}
For the field facing a rival of class $b$ with favorite $j$, write $M_b,D_b$ for this bidder's scores and put
\[
 H_{ab}(t)=\Prob(J=j,\ \text{class }a,\ D_b>t).
\]
The base term is $2\sum_b\pi_b\E M_b$. When both bidders prefer $j$ the loss is $\min(D_b,D'_a)$. Its expectation for the indicated classes is the integral of $H_{ab}(t)H_{ba}(t)$ by independence, since each score uses the other's fixed class. Summing over possible labels gives the bound
\begin{equation}\label{eq:pairud}
 2\sum_b\pi_b\E M_b
 -m\sum_{a,b>0}\int_0^\infty H_{ab}(t)H_{ba}(t)\dx t
\end{equation}
plus the corrections in \eqref{eq:bound}. For a positive class, whether the favorite is $j$ and the class itself are determined by the intervals of $v_j$ and the maximum over the other goods.

\paragraph{Three bidders.}
A bidder sees one distinct rival favorite with probability $1/m$ and two with probability $1-1/m$. Write $B_p$ for the mean $M$ plus the mean correction for one bidder facing $p$ distinct labels. When $p=1$ our field ignores priority classes. Conditional on the bidder's own favorite matching the single label, let $S(t)$ be the survival function of her premium. Only strict comparisons of the favorite's subinterval with the outside maximum's subinterval are counted. This is an unconditional joint survival multiplied by $m$, since a given label is the favorite with probability $1/m$. If all three favorites agree, the expected loss is
\[
 L_3=\int_0^\infty \big[3S(t)-1+(1-S(t))^3\big]\dx t.
\]
This follows by subtracting the survival function of the maximum from the sum of the three survival functions.

For $p=2$ order the two distinct rival labels by the class of their owners, breaking class ties by an independent fair permutation for each bidder. We can use a separate field for each ordered pair of class values. For distinct goods $j,l$, let
\[
 H_{abc}(t)=
 \Prob(\text{own class }a,\ D>t\mid J=j)
\]
when the field has rival classes $b,c$ attached to $j,l$ respectively. Use only strictly identified favorites. On $J=j$ the class is computed using $v_j$ and the larger of $v_l$ and the outside maximum. The probability can again be obtained by multiplying a joint probability by $m$, averaging over the two coordinate orders for equal rival classes. When exactly two bidders prefer $j$ and the third prefers $l$, the third bidder's class has law $\pi$. Conditioning on it leaves two independent own draws for the bidders in conflict. Thus the mean loss is
\[
 L_2=\sum_c\pi_c\sum_{a,b>0}\int_0^\infty H_{abc}(t)H_{bac}(t)\dx t .
\]
In particular the class of the third bidder is drawn \emph{once} for the pair. The probabilities of all equal favorites and exactly two equal favorites are $1/m^2$ and $3(m-1)/m^2$. The resulting upper bound is
\begin{equation}\label{eq:threeud}
 3\left[\frac{1}{m}\left(B_1-\frac{L_3}{3m}\right)
 +\frac{m-1}{m}\left(B_2-\frac{L_2}{m}\right)\right].
\end{equation}
Without class conditioning one can use an independent random order for the two labels and count strict subinterval comparisons directly. The same identity applies with $L_2$ the integral of the square of the conditional premium survival.

\subsection{Polynomial coefficients and rounding}
For $p$ uniform coordinates and one maximum with CDF $y^h$, $h=m-p$, the cell with maximum interval $j$ has probability $W_j/N^m$, where $W_j=(j+1)^h-j^h$. The score on a uniform axis is affine within the cell. For the maximum coordinate use degree $h$ to represent $h y^h+R_y$ and $h y^{h-1}$. On the fine interval $[a/r,(a+1)/r]$ with $r=N s$ and $s$ subdivisions per coarse interval, the coefficients of $y^h$ and $h y^{h-1}$ at index $k$ are respectively
\[
 \frac{a^{h-k}(a+1)^k}{r^h},\qquad
 \frac{(h-k)a^{h-k-1}(a+1)^k+k a^{h-k}(a+1)^{k-1}}{r^{h-1}} .
\]
Omit terms with zero multiplier. These identities follow by expanding the power of the affine interpolation between the endpoints and differentiating with respect to a common translation. The face term is affine in $y^h$. At a zero density coefficient the numerator is zero because the initial face vanishes. With three bidders the face unit is $10^{-13}$ and the scores are rounded up to $10^{-7}$. Weighted histograms evaluate the survival integrals by successive differences of distinct premiums.

For two bidders the field on $(x,y)$ uses the two-coordinate construction of \cref{app:two} with axis masses $1/N$ and $W_j/N^h$. More explicitly, if the two cumulative probabilities are $F_1,F_2$ at faces and the other interval has probability $w$, the respective base flux is $(F_k-1)(1+\ind\{\text{other interval is first}\}/w)/2$ on positive faces. Add the transverse differences of the same zero-boundary array divided by the transverse probability, with opposite signs on the two axes. This gives divergence one outside the origin cell and a nonpositive excess everywhere.

We further add nonnegative multiples of the two translations in opposite directions from each interior box, using displacements of one grid step along $(1,0),(0,1),(1,1),(1,-1)$. The sum of the two utility differences is nonnegative by convexity. To obtain equal \emph{physical} box weights, add the routed piecewise linear fluxes of \cref{app:two} to the density-weighted score numerator, with density $h y^{h-1}$ common to the two-dimensional integral. At a fixed $y$ node the first score is still affine in $x$, so the tensor product of degree one in $x$ and degree $h$ in $y$ works for both scores. The additional paths avoid the first $y$ interval. Rounding both scores up to $10^{-10}$ increases the relaxed feasible maximum. After computing the premiums from these same scores, rounding the premiums down to $10^{-6}$ only decreases the subtracted loss. The sign of this second rounding matters.

\section{Exact matching welfare and revenue}\label{app:matching}

\subsection{Expected net surplus}
Write $H_n^m(r)$ for the expected maximum weight of a matching with edge weights $v_{ij}-r$ for $n$ bidders and $m$ goods. Empty matches are allowed. Denote its realized value by $H^*$, with subscripts indicating the relevant submarket. For brevity write $H_n=H_n^m(r)$. Efficient welfare is $H_n^m(0)$. Away from ties the derivative of the realized maximum with respect to $r$ is minus the number of sales. Ties between distinct matchings have probability zero and the difference quotients are bounded by $n$. Thus \eqref{eq:pivot} gives expected revenue
\begin{equation}\label{eq:matchingrev}
 nH_{n-1}-(n-1)H_n-rH_n'(r).
\end{equation}

For one and two bidders,
\begin{align}
 H_1&=\int_r^1(1-z^m)\dx z,\\
 H_2&=2H_1-\frac1m\int_0^{1-r}\big((1-t)^m-r^m\big)^2\dx t.\label{eq:h2}
\end{align}
The only loss from allocating each bidder her own best positive edge occurs at a common favorite. For a specified good the event that it beats all other values and the reserve by more than $t$ has probability $\int_{r+t}^1(x-t)^{m-1}\dx x=((1-t)^m-r^m)/m$. When both bidders favor that good the smaller such margin is lost. Independence, the survival integral and the $m$ possible goods give \eqref{eq:h2}.

\subsection{Adding the third bidder}
For the first two bidders define an opportunity cost $P_j=H_2^*-H_{2,-j}^*$ by removing item $j$. Only items in a maximizing matching can have positive cost, so there are at most two. The gain from the third bidder is $\max(0,\max_j(v_{3j}-r-P_j))$. Conditional on the first two bidders, its expectation is
\[
 \int_r^1\left[1-\prod_{j=1}^m \big(z+\min(P_j,1-z)\big)\right]\dx z .
\]
Write $S(t)=\Prob(P_1>t)$ and $J(t,u)=\Prob(P_1>t,P_2>u)$. Expand the product, keeping terms of order at most two because all higher products vanish. Then integrate first in $z$, using symmetry in $t,u$ for the second-order term. This gives
\begin{align}
 H_3={}&H_2+H_1-\int_0^{1-r} S(t)\big((1-t)^m-r^m\big)\dx t \notag\\
 &-m\int_0^{1-r}\int_0^t J(t,u)\big((1-t)^{m-1}-r^{m-1}\big)\dx u\dx t.\label{eq:h3}
\end{align}
For instance, the coefficient of the last integral is $2\binom m2/(m-1)=m$.

\subsection{Computing the survival functions by changing two prices}\label{app:deletion}
Lower both bidders' values of item 1 by $t$ and of item 2 by $u$. We claim that the probability of selling both goods in the modified market is $J(t,u)$. To see this, an assignment selling both that still wins after the price changes must also win before them. Comparing it to assignments missing 1 or 2 proves $P_1\ge t$ and $P_2\ge u$, with strictness almost surely for sold goods. Conversely, suppose $P_1>t$ and $P_2>u$. The original optimum sells both goods, say 1 to the first bidder and 2 to the second. It still beats any assignment selling just one of these goods, by the corresponding deletion inequality. Let $A,B$ be the respective maxima over the other goods and the reserve. After deleting good 1, the allocation keeping good 2 in place and giving bidder 1 her outside choice has value $A+v_{22}-2r$. Hence $v_{11}-t>A$. Similarly $v_{22}-u>B$. Their sum beats any allocation using neither good, even if the outside choices conflict. The comparison with the swapped allocation is unchanged. This proves the claim. The one-good version gives $S(t)$ by changing the price of good 1 alone.

For a designated first and second good with shifts $a,b$ define, for $r\le z\le 1-a$,
\[
 Q_{ab}(z)=\int_r^z x^{m-2}\min(1,x+b)\dx x,\qquad
 C_{ab}=\int_r^{1-a} Q_{ab}(z)
 \frac{\min(z,1-b)^{m-1}-r^{m-1}}{m-1}\dx z.
\]
Use only $0\le a,b\le1-r$. The probability that the designated first good beats all alternatives and the reserve by more than $d$ is $Q_{ab}(1-a-d)$ for $0\le d\le1-a-r$, by conditioning on its shifted value minus $d$. Write $q_{ab}=Q_{ab}(1-a)$.

When the bidders want distinct goods with positive surplus, both get their favorite. When they want the same good, the bidder with the smaller margin over her next alternative gives it up. For a particular losing bidder, the probability that both want the first good and the loser takes the designated second good is $C_{ab}$. Indeed, let her shifted runner-up value be $x>r$ and her margin $d$. The other $m-2$ values must be below $x$, giving factor $x^{m-2}$. Integrate $x$ from $r$ to $\min(1-a-d,1-b)$, multiply by the other bidder's margin survival and substitute $z=1-a-d$. This yields the expression for $C_{ab}$. It follows that
\begin{align}
 S(t)&=2q_{t0}-q_{t0}^2+2(m-1)C_{0t},\label{eq:oneprice}\\
 J(t,u)&=2\big(q_{tu}q_{ut}+C_{tu}+C_{ut}\big).\label{eq:twoprice}
\end{align}
The first expression counts either bidder wanting item 1 or a collision on one of the other goods rerouting a bidder to item 1. The second counts distinct favorite assignments and collisions on either of the two goods. Split the integrals at $1-b$ whenever it lies in the integration range. On $0\le u\le t\le1-r$ all expressions are polynomials. We check both
\[
 mS(0)=-H_2'(r),\qquad 1-mS(0)+\binom m2J(0,0)=r^{2m}.
\]
The second identity is inclusion-exclusion for the event of no sale. All terms of \eqref{eq:h3} and \eqref{eq:matchingrev} can now be evaluated using rational arithmetic.

\subsection{An entry fee for three bidders}\label{app:fee}
For a bidder facing the other two, the pivot menu at reserve $r$ prices good $j$ at $r+P_j$. The identity follows by comparing the objective when the bidder gets $j$ with the maximum when she gets nothing. We raise every nonempty price on this menu by the same amount $a-r\ge0$ determined by the two rivals. Start from a common maximizing matching and drop a bidder whose net utility after the fee would be negative. Do not reassign dropped goods. The original choice still maximizes utility among nonempty options for a winner. A loser has no strictly beneficial option. Each bidder therefore obtains a utility maximizer in a menu independent of her report, and the retained matching is feasible.

Let $P=(P_j)_j$ and assume $a+\max_jP_j\le1$. At base price $a$, conditional expected payment is
\[
 T(a;P)=\sum_j(a+P_j)\int_a^{1-P_j}\prod_{k\ne j}\min(1,z+P_k)\dx z .
\]
Here $z=v_j-P_j$ is the winning net value before the common price. Differentiating the prefactors gives the sale probability $1-\prod_j(a+P_j)$, and the lower limits contribute $-m\prod_j(a+P_j)$. Thus
\[
 T'(a;P)=1-(m+1)\prod_j(a+P_j).
\]
Partition the at most two positive prices in descending order into $K_f$ intervals of length $(1-r)/K_f$, with a separate label for zero. In each resulting region $E$ compute the three unnormalized moments
\[
 (A,B,C)=\E\!\left[\ind_E\left(1,\sum_j P_j,\sum_{j<k}P_jP_k\right)\right].
\]
The atom with no positive price has mass $r^{2m}$. With one positive price its unnormalized survival is $m[S(t)-(m-1)J(t,0)]$, because no third price is positive. With two positive prices the density of their descending values $t>u>0$ is $m(m-1)\partial_t\partial_u J(t,u)$. The positive prices are almost surely distinct. Conditional on the winning assignment and the two deletion assignments, equality would equate two distinct affine welfare expressions, each retaining the other sold good. Polynomial integration over intervals, rectangles and diagonal triangles therefore suffices for all three moments.

For this region, take $r\le a\le1-\sup_E\max_j P_j$, using the bin endpoint as the supremum. The gain per bidder, including the probability of the region, is
\[
 A(a-r)-(m+1)\left[
 A\frac{a^{m+1}-r^{m+1}}{m+1}
 +B\frac{a^m-r^m}{m}+C\frac{a^{m-1}-r^{m-1}}{m-1}\right].
\]
Add three times the sum of these gains to \eqref{eq:matchingrev}. We integrate each region exactly and verify that its moments sum with the other regions to the total mass and the two moments from the survival integrals.
 
\subsection{Revenue of the two-bidder priority auction}
For the price function of \cref{sec:lower}, let $d_*=z^{-1}(1)$. The event $D>d$ requires $T>z(d)$ and the other values below $T-d$. For $0\le d\le d_*$,
\[
 \Prob(D>d)=m\int_{z(d)}^1(x-d)^{m-1}\dx x=(1-d)^m-s(d)^m .
\]
At rival priority $d$, no sale to the bidder has probability $z(d)s(d)^{m-1}$. A premium is paid when the specified item wins by more than $d$ over all alternatives and clears its price. This event has probability $\Prob(D>d)/m$ up to null ties. The bidder's conditional payment is
\[
 R(d)=s(d)\big[1-z(d)s(d)^{m-1}\big]+d\Prob(D>d)/m .
\]
The total expected payment is $2\E R(D)$, with atom $s(0)^m$ at zero and density $m[(1-d)^{m-1}+s(d)^{m-1}s'(d)]$ elsewhere on the support. On each affine piece the integrand has degree at most $2m$. We verify quadrature moments through that degree using rational arithmetic.

\section{Integration and sampling for lower bounds}\label{app:low}

\subsection{Conditional prices on two items}\label{app:menu}
With the two single prices clipped at one for integration, write them as $P,Q$ and write $C$ for the bundle price. Clipping affects only ties at the support boundary. We verify $\max(P,Q)\le C\le P+Q$ at all vertices of each affine price region, which suffices throughout that region. Good 1 alone is bought on $v_1\ge P$, $v_2\le C-P$ and good 2 alone on the symmetric region. The bundle region has $v_1\ge C-Q$, $v_2\ge C-P$, $v_1+v_2\ge C$. Boundaries have zero probability. Set $a=1-C+Q$, $b=1-C+P$, $z=P+Q-C$. The conditional revenue for uniform values is
\[
 P(1-P)(C-P)+Q(1-Q)(C-Q)+C(ab-z^2/2).
\]
For independent $\mathrm{Beta}(1,2)$ values it is
\[
 P(1-P)^2(1-b^2)+Q(1-Q)^2(1-a^2)
 +C\left[a^2b^2-2abz^2+\frac{4(a+b)z^3-z^4}{6}\right].
\]
Indeed the excluded triangle in the bundle rectangle has density $4(a-u)(b-v)$ on $u,v\ge0$, $u+v<z$, after translation to the lower corner.

For the rival distribution put $x=\min(T_1,T_2)$ and $y=\max(T_1,T_2)$, with common marginal CDF $F$ and density $f$. A single rival gives $Z=x+y$ and density $2f(x)f(y)$ on $x<y$. With two rivals there are two cases.
\begin{itemize}
 \item If the same rival attains both maxima, $Z=x+y$ and the density is $4f(x)f(y)F(x)F(y)$. There are two choices of this rival and two orders of the maxima.
 \item Otherwise each rival supplies one maximum. For $y<z<x+y$ the joint density of $x,y,Z=z$ is
 \[
 4f(x)f(y)\frac{\partial}{\partial z}\big[F(z-y)F(z-x)\big].
 \]
 The two losing coordinates must be below $z-y$ and $z-x$ for the total bids to be at most $z$. These limits already imply the individual upper bounds on the losing coordinates.
\end{itemize}
Splitting the price maxima into affine regions gives a polynomial integrand on each polytope. We integrate on simplices with rational weights verified on monomials through the required degree. The single-bidder expectation is multiplied by the number of bidders. For three bidders the total degree is at most five for uniform values and ten for the beta law. For example, the latter conditional revenue has degree at most five and the density of the three rival statistics has degree at most five. The integrated rival mass is checked to be one.

\subsection{Affine maximizers}\label{app:volume}
Compute the expected terms in \eqref{eq:pivot} separately. For the zeroed report retain all candidate outcomes, merging identical restrictions by their highest offset. A fixed outcome wins where its affine score dominates every competing score. After merging identical scores, ties between distinct affine forms have measure zero. The irregular density is constant on each side of its breakpoint, so we intersect each winning region with these boxes. In low dimensions we triangulate by coning a vertex to facets not incident to it. Every proposed vertex is checked against the original inequalities using rational arithmetic. We check coverage by summing the integrated masses to one.

For larger regions we fix the order of bidders on each item. The successive differences of ordered uniform values, ending with the smallest value, have unit absolute Jacobian. Their domain is a product of simplices. A beta coordinate is the minimum of two independent uniforms, so the same procedure applies after ordering both uniforms per bidder. For example, with two bidders the two minima have ranks $(2,4)$ or $(3,4)$ in descending order of the four uniforms. For a fixed order of the two minima, the two draws of the higher bidder can occupy positions $(1,2)$, $(1,3)$ or $(2,3)$. The two draws of each bidder can be exchanged, giving four permutations for ranks $(2,4)$ and eight for ranks $(3,4)$. We restore the multiplicities of all bidder and item orders. An outcome can be discarded when another outcome costs no more and assigns every item to a weakly higher value throughout the order region.

\paragraph{A finite integral formula.}
Let $P$ be a simple $d$-dimensional polytope. For vertex $v$, write $A_v$ for the matrix of the $d$ active outward normals as rows and $w_{vj}$ for the columns of $A_v^{-1}$. Choose $g$ with $g\cdot w_{vj}\ne0$ on every edge. For $\ell(x)=g\cdot x+b$ and integer $k\ge0$,
\begin{equation}\label{eq:poly}
 \int_P\ell(x)^k\dx x=
 \frac{k!}{(d+k)!}\sum_v
 \frac{|\det A_v^{-1}|\,\ell(v)^{d+k}}{\prod_{j=1}^d g\cdot w_{vj}} .
\end{equation}
For completeness, apply the divergence theorem to $a e^{t\ell(x)}$ with $g\cdot a=1$ and $t\ne0$. The integral of $e^{t\ell}$ over $P$ is the sum of its facet integrals weighted by $(a\cdot n_F)/t$, with $n_F$ a unit outward normal. Induct on dimension from a single point. On facet $j$ at $v$ the other $d-1$ columns form the edge basis there, with parallelepiped area $|\det A_v^{-1}|\|(A_v)_{j,\cdot}\|$ since the omitted column has normal component $1/\|(A_v)_{j,\cdot}\|$. Combining the incident facets over the common denominator leaves
$\sum_j(A_v a)_j(g\cdot w_{vj})=g\cdot a=1$.
This gives the vertex sum with numerator $e^{t\ell(v)}$ and a common factor $t^{-d}$. Equating coefficients of $t^k$ proves \eqref{eq:poly}. Use $k=0$ for volume and differentiate the $k=1$ formula with $\ell$ replaced by $\ell+\epsilon f$ at zero for any affine payment term $f$.

We successively clip the product of simplices by score inequalities. A new vertex lies on a crossing edge, so retained vertices and valid edge intersections suffice. Perturb right sides of the cuts by positive multiples of a common infinitesimal, comparing constant and linear terms in that order. The calculation aborts on an unresolved vertex incidence or a zero edge denominator. In the limit the perturbed regions converge up to their zero-volume boundaries. With normals fixed, the formula is continuous in vertex locations. We round each signed vertex contribution down in units of $10^{-45}$ and add one unit per term for the upper endpoint. We check that the volume intervals enclose the known mass of each order region and propagate both signs in \eqref{eq:pivot}.

\paragraph{Deterministic five-good alternatives.}
Separate mechanisms on disjoint groups of additive goods can be run simultaneously since utilities add and each component is truthful. Two copies of a two-good auction leave one good. For three bidders and a second-price sale with reserve $r$, expected payment on this last good is
\[
 r[1-F(r)^3]+\int_r^{b}(1-3F(t)^2+2F(t)^3)\dx t ,
\]
where $b$ is the upper endpoint. The integrand is the probability of at least two bids above $t$. For beta values we use $r=333333/10^6$.

For the irregular good use the upper-tail quantile $q=1-F(v)$ and revenue curve $R(q)=qF^{-1}(1-q)$. Its pieces are $q-\tfrac52 q^2$ for $q\le1/4$ and $(q-q^2)/2$ otherwise. Let $a=1/(10-2\sqrt5)$ and $b=\sqrt5\,a$. The tangents at $a,b$ have equal slope and equal intercept $5a^2/2=b^2/2$. Replace the curve between them by the common tangent, obtaining $\bar R$. Allocate to the highest nonnegative $\bar R'(q)$ with fixed tie breaking and charge the winning threshold. This is monotone in the bid. By integrating the threshold payment along the quantile, its expectation equals the integral of allocation times $R'$. On $[a,b]$ the allocation is constant in a bidder's own quantile for fixed rivals, so one can replace $R'$ by $\bar R'$ there since the integrals agree. The smallest of three uniform quantiles has density $3(1-q)^2$. Thus this sale earns $3\int_0^{1/2}(1-q)^2\bar R'(q)\dx q$, enclosed from below by $0.296858370127875$.

\subsection{An independent lower confidence endpoint}\label{app:confidence}
For each of five fixed additive menus, draw $N=2^{26}$ independent profiles of box indices after training. The claim below assumes independent uniform indices. We use a pseudorandom implementation with recorded seeds. Uniform draws use $10^8$ equal bins and beta draws use the smaller of two independent uniform indices. For the irregular law the quantile map is $u/2$ up to $3/4$ and $(5u-3)/2$ above it. Its breakpoint is on the grid. A coordinate differs from its lower endpoint by at most $\delta=10^{-8}$ in the first two laws and $5/(2\cdot10^8)$ in the last.

Let $H^0,H^0_{-i}$ be the full and zeroed maxima at the lower endpoints of the box. Any allocation's score increases by at most $m\delta$ within it. The winning offset is therefore at most $b_*$, the largest offset among outcomes whose lower-corner score is at least $H^0-m\delta$. From \eqref{eq:pivot} and nonnegative payments, a lower bound on the entire box is
\[
 Y=\max\left\{0,\sum_i H^0_{-i}-(n-1)(H^0+m\delta)-b_*\right\}.
\]
It satisfies $0\le Y\le m$ since each item value is at most one. This estimate covers ties and requires no assumption about which outcome wins inside a box.

Let $Y_1,\ldots,Y_N$ be the independent box bounds and set
\[
 V=\frac1N\sum_{j=1}^{N/2}(Y_{2j}-Y_{2j-1})^2,\qquad
 V_+=V+\frac{m^2}{2}\sqrt{\frac{t}{N}}.
\]
Each independent half squared difference lies in $[0,m^2/2]$ with mean $\operatorname{Var}(Y)$. Hoeffding's inequality on the $N/2$ pairs gives $\operatorname{Var}(Y)\le V_+$ except with probability $e^{-t}$. The one-sided Bernstein inequality with the true variance gives a second event of failure probability at most $e^{-t}$. On their intersection,
\begin{equation}\label{eq:confidence}
 \E[\text{payment}]\ge \E Y\ge
 \bar Y-\sqrt{\frac{2V_+ t}{N}}-\frac{2mt}{3N}.
\end{equation}
Indeed the displayed deduction dominates the positive root $z$ of $Nz^2=2t(\operatorname{Var}(Y)+mz/3)$. Neither event needs to be independent of the other. At $t=30$, a union bound for all five candidate menus gives failure probability at most $10e^{-30}<10^{-12}$, even after selecting the better of this and a deterministic endpoint. We accumulate payments and squared differences as integers and round square roots upward using integer square roots plus one unit at $10^{-20}$ precision.

\section{Numerical specification}\label{app:reproduce}
{The grids and menus below apply to \cref{tab:main}. See \cref{app:ten} for the four additional settings in \cref{tab:ten}.}
\begin{table}[t]\centering\small
\caption{Verification grids. The two three-bidder unit-demand entries per row correspond to one and two distinct rival favorites. A dash denotes a parameter that is not used.}\label{tab:grid}
\begin{tabular}{@{}lrrrl@{}}\toprule
Setting & Intervals & Classes & Subdivisions & Additional parameters\\\midrule
$\mathrm{U}_{2,2}$ & 128 & 128 & 128 & 3 transfer passes\\
$\mathrm{U}_{3,2}$ & 32 & 16 & 48 & $R=10$ opponent groups\\
$\mathrm{U}_{3,3}$ & 12 & 6 & 288 & --\\
$\mathrm{U}_{2,5}$ & 12 & 4 & 192 & --\\
$\mathrm{U}_{3,5}$ & 7 & 3 & 256 & --\\
$\mathrm{B}_{2,2}$ & 64 & 64 & 128 & 9 transfer passes\\
$\mathrm{B}_{3,2}$ & 32 & 24 & 40 & $R=8$ opponent groups\\
$\mathrm{B}_{2,5}$ & 13 & 5 & 36 & --\\
$\mathrm{B}_{3,5}$ & 6 & 3 & 72 & --\\
$\mathrm{I}_{3,2}$ & 32 & 18 & 30 & $R=12$ opponent groups\\
$\mathrm{I}_{3,5}$ & 6 & 3 & 128 & --\\
$\mathrm{UD}_{2,5}$ & 112 & 16 & 8 & Four chord directions\\
$\mathrm{UD}_{2,10}$ & 128 & 14 & 12 & Four chord directions\\
$\mathrm{UD}_{3,5}$ & 144, 44 & --, 5 & 12, 4 & Low intervals 67, 22\\
$\mathrm{UD}_{3,10}$ & 144, 36 & --, 4 & 24, 6 & Low intervals 91, 23\\
\bottomrule\end{tabular}\end{table}

\paragraph{Which verifier is used.}
In \cref{tab:grid} intervals count own cells per coordinate, classes count rival bins per coordinate for additive values, and subdivisions refine integration. The two-bidder two-good rows use \cref{app:two} with the subdivision count applied to the rival quantile. The uniform row additionally uses a $32$ by $32$ translation grid with steps $(1,0),(0,1),(1,\pm1),(2,\pm1),(1,\pm2)$ and their negatives. The three-bidder two-good rows use the construction in \cref{app:threshold} when a group count is given. Other additive rows use the finite score distributions of \cref{sec:nodes}. For irregular coordinates, half the intervals equally divide $[0,3/8]$ and half equally divide $[3/8,1]$. The other additive grids divide $[0,1]$ equally in value. With $L$ intervals and $K$ classes the default class of zero-based interval $i$ is $\lfloor iK/L\rfloor$. The following exceptions list the indices where a new class starts.
\begin{center}\small
\begin{tabular}{@{}l p{.79\linewidth}@{}}
$\mathrm{U}_{3,3}$ & 4, 6, 8, 10, 11\\
$\mathrm{U}_{2,5}$ & 5, 8, 10\\
$\mathrm{B}_{3,2}$ & 2, 4, 5, 6, 7, 8, 9, 10, 11, 12, 13, 14, 15, 16, 17, 18, 19, 20, 21, 22, 24, 25, 28\\
$\mathrm{B}_{3,5}$ & 2, 3\\
$\mathrm{I}_{3,2}$ & 3, 5, 6, 7, 8, 9, 10, 11, 12, 13, 21, 23, 24, 26, 27, 29, 30\\

\end{tabular}
\end{center}

For unit demand, a class summarizes the top two interval indices $i\ge j$. Set the class to zero if $i=j$. Otherwise with $G$ classes use
\[
 \min\{G-1,\,1+\max(0,\lfloor(G-1)w\rfloor)\},\quad
 w=\begin{cases}
 \min(10(i-j),10i-6N)/(4N),&m=5,\\
 \min(9(i-j),9i-7N)/(2N),&m=10.
 \end{cases}
\]
For three bidders, the low interval count gives the size of the initial segment used for $g_j$ in \cref{app:faces}, separately for each field dimension. A dash means the relevant field does not condition on priority classes. The timing experiment uses $(L,K,s)=(4,2,48),(6,2,18),(10,2,10)$ for uniform, beta and irregular values, respectively, with rival cuts at indices $2,2,4$.

\paragraph{Two-good conditional prices.}
Set $a(C)=A+\lambda(C-p)$ and $G(t)=p$ for $t\le d=c+q$. For $d<t\le A$ interpolate the right limit and the next three quarter-interval values $g_0,\ldots,g_3$ to the endpoint $A+c$. Above $A$ take $G(t)=t+c$. All entries in the following array are in millionths.
\begin{center}\small
\begin{adjustbox}{max width=\linewidth}
\begin{tabular}{@{}lrrrrrrrrr@{}}\toprule
Setting & $A$ & $c$ & $q$ & $p$ & $g_0$ & $g_1$ & $g_2$ & $g_3$ & $\lambda$\\\midrule
\(\mathrm{U}_{3,2}\) & $666981$ & $373003$ & $153347$ & $861898$ & $938025$ & $959724$ & $981800$ & $755584$ & $-2498$\\

$\B_{3,2}$ &496008&171474&181988&553462&580913&596837&615255&634868&$-71537$\\
$\B_{2,2}$ &495003&150742&201205&553474&571789&--&602806&623482&0\\\bottomrule
\end{tabular}
\end{adjustbox}
\end{center}
The missing knot is omitted and the two neighboring knots are connected directly.

\paragraph{Prices for deterministic integrals.}
The following costs are $-b_A$ in units of $10^{-4}$, with each pattern listing the positive bundle sizes in decreasing order. For example, $41$ allocates four items to one bidder and one to another. Include all assignments of a listed pattern and omit all other patterns.
\begin{center}\small
\begin{tabular}{@{}llp{.47\linewidth}@{}}\toprule
Setting & Patterns & Costs\\\midrule
$\U_{3,3}$ & $\emptyset,1,2,11,3,21,111$ & 0, 7012, 11275, 13496, 14108, 16395, 18671\\
$\U_{2,5}$ & $\emptyset,1,2,11,3,21,4,31,22,5,41,32$ & 0, 8079, 13823, 16049, 17975, 21804, 20173, 24546, 25565, 21854, 25948, 26878\\
$\U_{3,5}$ & $\emptyset,5,41,32,311,221,4$ & 0, 23539, 26455, 27387, 29814, 30379, 20719\\
$\B_{2,5}$ & $\emptyset,5,41,32,1$ & 0, 13323, 17217, 18102, 6595\\\bottomrule
\end{tabular}
\end{center}
For $\Irr_{3,2}$ include the empty outcome and all bidder and item permutations of the following lotteries. Each row gives one outcome and its item probabilities. Costs have unit $10^{-8}$.
\begin{center}\small
\begin{tabular}{@{}llr@{}}\toprule
First good & Second good & Cost\\\midrule
$(0,0,0)$ & $(0,0,1)$ &45208920\\
$(0,0,1)$ & $(0,0,1)$ &45212650\\
$(0,0,1)$ & $(0,1,0)$ &72174000\\
$(0,0,0)$ & $(0,0,0.48)$ &14582440\\
$(0,0,0.52)$ & $(0,0.52,0)$ &31589860\\\bottomrule
\end{tabular}
\end{center}
Each probability vector has sum at most one. Independent item lotteries realize it. The two pairs in the deterministic alternatives of \cref{tab:hold} use these same two-good rules for the corresponding law.

\paragraph{Prices for the holdout menus.}
For three bidders, list the patterns in this order.
\[\emptyset,1,2,11,3,21,111,4,31,22,211,5,41,32,311,221.\]
For two bidders omit patterns with three parts. Entries are costs in units of $10^{-8}$ for all three laws.
\begin{center}\small
\begin{tabular}{@{}lp{.82\linewidth}@{}}
$\mathrm{U}_{2,5}$ & 0, 80787571, 138226165, 160487316, 179751443, 218035037, 201728953, 245459178, 255645866, 218536593, 259475097, 268778029\\[3pt]
$\mathrm{B}_{2,5}$ & 0, 63986969, 139073644, 128409397, 116275820, 183510031, 130467987, 170771166, 179261275, 132356016, 171873702, 179308772\\[3pt]
$\mathrm{U}_{3,5}$ & 0, 83075263, 136149667, 161947952, 186253535, 210266232, 232466894, 215115102, 247416815, 252991409, 275876639, 240635548, 272202417, 279850371, 302055019, 305470208\\[3pt]
$\mathrm{B}_{3,5}$ & 0, 66023951, 97672733, 124738415, 120118155, 153866161, 500000000, 133885596, 169317405, 174847567, 500000000, 142963026, 176196205, 183397201, 205179760, 211052032\\[3pt]
$\mathrm{I}_{3,5}$ & 0, 73501534, 108370507, 152603155, 117829656, 162437068, 194242607, 119263825, 485538503, 173765819, 248043570, 121323690, 168950687, 174952973, 208725178, 213418567\\[3pt]

\end{tabular}
\end{center}
We use separate NumPy PCG64 streams for each fixed menu, with seeds $11220269755$, $11220267855$, $11220269765$, $11220267865$ and $11220268565$ in displayed order. We draw 32-bit integer box indices from $0$ through $10^8-1$ in consecutive batches of $2^{15}$ profiles, with the item index varying fastest within each bidder. For beta values take the minimum of two independent arrays per batch.

\paragraph{Unit-demand parameters.}
The two-bidder priority menus use 19 price ordinates in units of $10^{-7}$ starting at $d=0$. Successive abscissae are spaced by $0.02058$ for five goods and $0.014569$ for ten goods.
\begin{center}\small
\begin{tabular}{@{}lp{.82\linewidth}@{}}
$\UD_{2,5}$ & 6988261, 6959807, 6932354, 6905799, 6880214, 6855633, 6832119, 6809741, 6788592, 6768785, 6750467, 6733816, 6719076, 6706544, 6696634, 6689856, 6687078, 6690834, 6673397
\\[4pt]
$\UD_{2,10}$ & 7867926, 7855999, 7844425, 7833181, 7822303, 7811812, 7801745, 7792145, 7783064, 7774568, 7766746, 7759699, 7753567, 7748531, 7744805, 7742779, 7742503, 7657412, 7645029
\\
\end{tabular}
\end{center}
For three bidders use $K_f=64$ in \cref{app:fee} with base reserves $0.6662794$ and $0.7733678$ for five and ten goods, respectively. In a price region with upper bin endpoint $t$, raise the common price to $1-t$ if the marginal gain there is nonnegative. If the marginal gain at the reserve is negative, leave the price unchanged. Otherwise choose the largest multiple of $10^{-7}$ between the reserve and $1-t$ with nonnegative marginal gain. We check the adjacent grid point using rational comparisons. The marginal gain is decreasing, so this rule is well defined on all positive-mass regions.

\section{Three additive bidders and ten goods}\label{app:ten}

\subsection{What each bidder's field can see}
\Cref{tab:tengrid} specifies one grid for each law in \cref{tab:ten}. {An entry labeled by $\alpha$ uses \eqref{eq:weighted-grid} and the rounding rule in \cref{app:grid-study}. The notation $6\to7$ indicates one additional split of a six-interval grid, as specified below.}{} {For an explicit mass vector,} {normalize}{} the $L$ entries of the mass vector to sum to one and apply the inverse CDF to their cumulative sums. The resulting intervals are in increasing order. The first $d$ intervals form the low region used to initialize the search in \cref{app:faces}. Write $b_{ij}=0$ for a bid in the first $c$ intervals and $b_{ij}=1$ otherwise. A fixed convention assigns boundary points to one interval. For bidder $i$ define the rival bit on good $j$ by
\[
 a^{\rm riv}_{ij}=\max_{k\ne i} b_{kj}.
\]
The field depends on the rivals only through these ten bits. A bidder cannot change the choice of her own field. The field uses the same parameters after relabeling the bidders or the goods. On a target good a line is indexed by its rival bit and the multiset of nine pairs of an own interval and a rival bit. There are $2\binom{2L+8}{9}$ such lines, each with $L-1$ shared interior faces. These restrictions apply to the certificate alone.

\begin{table}[tbp]\centering\small
\caption[Numerical specification for the ten-item bounds]{Numerical specification for \cref{tab:ten}. {Each grid has seven intervals. The arrow denotes refinement of a six-interval grid.}{} The second panel records the evaluation of the lower endpoints.}\label{tab:tengrid}
\begin{tabular}{@{}lcrrrrr@{}}\toprule
Setting & {Grid}{} & $c$ & $d$ & $J$ & $G$ & $\Delta_{\rm bal}$ (upper)\\\midrule
$\U_{3,10}$ & $L=7,\ \alpha=2/3$ & 3 & 2 & 128 & 262144 & 0.0000000265\\
$\B_{3,10}$ & $L=7,\ \alpha=2/3$ & 3 & 2 & 128 & 262144 & 0.0000000265\\
$\B^{1/2,1/2}_{3,10}$ & $L=7,\ \alpha=2/3$ & 3 & 2 & 128 & 262144 & 0.0000000282\\
$\Irr_{3,10}$ & $6\to 7,\ \alpha=2/3$ & 2 & 1 & 128 & 262144 & 0.0000000537\\
\bottomrule\end{tabular}\par\medskip
\begin{tabular}{@{}lrrrrr@{}}\toprule
Setting & Deterministic & Box mean & Deduction & Seed & $\delta\,10^8$\\\midrule
$\U_{3,10}$ & 5.683076 & 5.942700 & 0.001220 & 81220261315 & 1\\
$\B_{3,10}$ & 3.511122 & 3.996815 & 0.001077 & 81220261296 & 1\\
$\B^{1/2,1/2}_{3,10}$ & 5.755743 & 6.265678 & 0.001524 & 81220261295 & 601\\
$\Irr_{3,10}$ & 3.098699 & 3.718160 & 0.001218 & 81220261303 & 5\\
\bottomrule\end{tabular}\end{table}

{For $\U$, $\Irr$ and $\B^{1/2,1/2}$ we compare fitting a seven-interval field from scratch with refining one interval of a six-interval field. In the latter case the cutoff and the low region retain their original endpoints. For $\U$ we bisect the fourth interval in quantile. For $\Irr$ we split the interval containing $3/8$ at that value. Both parent grids use $\alpha=2/3$. For $\B^{1/2,1/2}$ we bisect the fourth interval of the mass vector $(18,8,6,6,5,5)$. Before refitting, a split at fraction $\lambda$ of the parent probability inserts the shared face $(1-\lambda)R^-+\lambda R^+$. On other coordinates we map both children to their parent. This initialization represents the same interpolant in exact arithmetic. We verify each refitted field separately and keep the smallest certified upper bound for each law.}

For evaluation we condition on \emph{all} thirty bits. Unlike conditioning only on the maxima of rival bits, this gives a product of events on individual coordinates. For bidder $i$, the conditional score law depends on $(b_{ij},a^{\rm riv}_{ij})$ on the target and on the counts of the four possible pairs on the other goods. There are $4\binom{12}{3}=880$ laws. In a group of $h$ other goods with the same pair, let $h_k$ count own intervals of index $k$. If $p_k$ is the interval probability conditional on the own bit, the weight of these counts is $h!\prod_k \frac{p_k^{h_k}}{h_k!}$. Multiply these weights across the four groups and use the target interval's conditional mass on its line.

For the outer expectation, a good has eight possible three-bit columns. Enumerate the target column and the multiplicities of columns on the remaining goods, giving $8\binom{16}{7}=91{,}520$ possibilities. Weight each by the target probability and the multinomial probability of the multiplicities. Map each to the unordered triple of conditional laws for the target. Adding weights for identical triples leaves $16{,}736$ terms. This last aggregation works because the product in \eqref{eq:product} is symmetric. Multiplying the expectation by ten uses symmetry of the certificate and the prior.

\subsection{One-sided evaluation of a fixed field}
Store faces as multiples of $10^{-11}$, with the two exterior faces on every line set to zero. We use the following upper bound on the correction in \eqref{eq:bound},
\[
 \Delta_{\rm bal}=30\max_{\text{own cells and rival bits}}
       \left(\sum_{j=1}^{10}a_j-1\right)_+ .
\]
Indeed, utility after normalization is at most ten for each of the three bidders. Enumerating the multisets of ten interval and rival-bit pairs covers the maximum, with repeated pairs contributing their multiplicities.

{For $\U$ and $\B$, subdivide each interval into $J$ equal parts in value and use \cref{lem:nodes}. For $\Irr$ partition each interval into $J$ parts in quantile, including any interior density jump as a subdivision point as described in \cref{app:grid-study}. On each part the density is constant.}{} For $\B^{1/2,1/2}$ use $J$ equal subdivisions in quantile instead. On a coarse quantile interval the face interpolant $R$ has constant derivative $a$ and the score is $s=v+v'R$, with $v(q)=(1-\cos(\pi q))/2$. Thus
\[
 s''=v''(1+2a)+v'''R,\qquad
 |s''|\le M=5+10|a|+16\max(|R^-|,|R^+|).
\]
On a subinterval of length $h$, the linear interpolant of $s$ plus $Mh^2/8$ dominates $s$ by the interpolation remainder. Use its two endpoint scores with equal masses. Equivalently, choose the right endpoint with probability equal to the relative position in the subinterval. Its conditional mean score dominates the original score. The two conditional quantile densities in rescaled coordinates are $2(1-t)$ and $2t$, so the pooling argument of \cref{lem:nodes} still applies. This avoids evaluating the infinite density at zero or one.

We enclose the value term and coefficients of the two signed faces at precision $10^{-12}$. For a positive face use the upper end of the coefficient interval, for a negative face the lower end. Trigonometric evaluations use interval arithmetic. Round the interpolation allowance upward, round raw scores up to multiples of $10^{-8}$, and pool with exact masses within each own bit on each line. Coincident endpoints of consecutive linear pieces with the same score can be merged. Write $Z_i$ for the nonnegative part of the resulting bidder score rounded up to multiples of $1/G$. Given the complete bit profile, set
\[
 C_i(k)=10^{-9}\left\lfloor 10^9\Prob(GZ_i\le k\mid b)\right\rfloor,\qquad
 e_i=10^{-9}\left\lceil 10^9\E[(GZ_i-2G)_+\mid b]\right\rceil.
\]
The conditional contribution of this item is bounded by
\[
 \frac{1}{G}\left[\sum_{k=0}^{2G-1}\left(1-\prod_{i=1}^3 C_i(k)\right)
        +\sum_{i=1}^3 e_i\right].
\]
The sum bounds the expected clipped maximum by the integer tail formula and conditional independence. The excess of the maximum is at most the sum of the individual excesses. Products and probability weights use integer arithmetic. We add the balance correction once after summing all items.

{
\subsection{Grids for the sensitivity calculation}\label{app:grid-study}
In \cref{tab:gridstudy} the reference, shifted and weighted grids use $(c,d)=(3,2)$ except for $\Irr$, which uses $(2,1)$. The fixed-cut runs all use $(2,1)$. Their respective mass vectors in row order are
\[
 (4,2,2,2,1,1),\quad(28,20,7,5,3,1),\quad
 (20,5,5,5,5,10),\quad(4,4,4,2,1,1).
\]
The cutoff value is $1/2$ for the first three laws and $1/4$ for $\Irr$. This choice also preserves the upper endpoint of the low region except for $\B$, where it moves from $1/3$ to $1/4$. Each fit uses six quadrature points per interval and 384 bins per unit of score. Verification uses $J=128$ and $G=262144$. The main revenue table selects among verified fields, including fits with other grid sizes and search budgets.

For $\U$, \eqref{eq:weighted-grid} gives $v_k=(k/L)^{1/(1+\alpha)}$. For a beta density with parameters $(a,b)$, use the $k/L$ quantile of the beta law with parameters $(a+\alpha,b)$. For $\Irr$, invert the piecewise integral in \eqref{eq:weighted-grid}. We round the edges to multiples of $10^{-8}$ in value for $\U,\B$ and in original quantile for $\B^{1/2,1/2},\Irr$. These rounded edges define the field that we verify. If a coarse interval crosses the density jump, move the nearest interior subdivision point in quantile to the jump. Integrate each side with its own density and retain the same face interpolant across the full interval.

\begin{table}[tbp]\centering\small
\caption{Verified upper bounds at three exponents in \eqref{eq:weighted-grid}, rounded up. The middle column repeats the weighted grid of \cref{tab:gridstudy}.}\label{tab:gridexp}
\begin{tabular}{@{}lrrr@{}}\toprule
Law & $\alpha=1/3$ & $\alpha=2/3$ & $\alpha=1$\\\midrule
$\U$ & 6.146322 & 6.143936 & 6.152553\\
$\B$ & 4.127259 & 4.124625 & 4.129878\\
$\B^{1/2,1/2}$ & 6.492044 & 6.492339 & 6.510775\\
$\Irr$ & 3.913792 & 3.887318 & 3.888556\\
\bottomrule\end{tabular}\end{table}

Among the three exponents in \cref{tab:gridexp}, $2/3$ gives the tightest bound in three of the four settings. For $\B^{1/2,1/2}$ the exponent $1/3$ improves on $2/3$ by less than $0.0003$ in revenue. {A six-interval grid with relative masses $(18,8,6,6,5,5)$ and $(c,d)=(3,2)$ lowers the bound by a further $0.00327$ for this law.}{}

The rounded grids can have large probability denominators. We round each slope up to a multiple of $10^{-12}$ before bounding $\Delta_{\rm bal}$. For a line of conditional probability $p$ under the full bit profile, set $p^- = 10^{-15}\lfloor 10^{15}p\rfloor$ and $p^+=p^-+10^{-15}$. We retain exact relative masses on that line. For $C_i(k)$ we multiply the line's CDF by $p^-$ before summing over lines and rounding down. For $e_i$ we multiply each pooled block's conditional mass on the line by $p^+$, round the product up to a multiple of $10^{-15}$ and use that mass for its nonnegative excess. Thus the resulting $C_i(k)$ can only decrease and $e_i$ can only increase. Both changes preserve the upper bound. Probabilities of complete bit profiles are exact.
}

\subsection{Revenues of count menus}
For a count vector $z=(z_1,z_2,z_3)$ let $p(z)$ be the decreasing list of its positive entries. Every disjoint assignment is available at offset $-C(p(z))$ from \cref{tab:tenprices}. With $D_0(0)=0$ and impossible states assigned $-\infty$, the largest value at counts $z$ after $j$ goods satisfies
\[
 D_j(z)=\max\left\{D_{j-1}(z),\ \max_{i:z_i>0}\big[D_{j-1}(z-\mathbf e_i)+v_{ij}\big]\right\}.
\]
The two choices leave good $j$ unsold or give it to bidder $i$. There are $\binom{13}{3}=286$ states and $67$ count patterns. Subtract the cost and maximize over states to obtain $H$. For $H_{-i}$ restrict to states with $z_i=0$ and replace the cost by the minimum over assigning any number of the unused goods to bidder $i$. Those goods have zero value to her at this report. This preserves all options of the zeroed maximization in \eqref{eq:pivot}.

\begin{table}[tbp]\centering\footnotesize\setlength{\tabcolsep}{3.8pt}
\caption{Count menu costs for \cref{tab:ten}, in units of $10^{-5}$. Each half lists the sorted positive counts and four costs. The offset is the negative cost.}\label{tab:tenprices}
\begin{tabular}{@{}lrrrr@{\hspace{14pt}}lrrrr@{}}\toprule
Counts & $\U$ & $\B$ & $\B^{1/2,1/2}$ & $\Irr$ & Counts & $\U$ & $\B$ & $\B^{1/2,1/2}$ & $\Irr$\\\midrule
$\emptyset$ & 0 & 0 & 0 & 0 & $(5,3)$ & 348973 & 129050 & 466582 & 127888\\
$(1)$ & 70437 & 45317 & 77210 & 49135 & $(4,4)$ & 351055 & 132210 & 467894 & 129234\\
$(2)$ & 110179 & 56196 & 132011 & 66726 & $(6,1,1)$ & 368559 & 158716 & 482798 & 161091\\
$(1,1)$ & 140881 & 90633 & 159391 & 98271 & $(5,2,1)$ & 384781 & 171706 & 501126 & 178611\\
$(3)$ & 142615 & 64382 & 143632 & 69576 & $(4,3,1)$ & 397706 & 178684 & 507232 & 179005\\
$(2,1)$ & 180686 & 101513 & 174906 & 115862 & $(4,2,2)$ & 402018 & 183086 & 517561 & 196950\\
$(1,1,1)$ & 211322 & 135950 & 241585 & 147406 & $(3,3,2)$ & 404100 & 186916 & 515048 & 205348\\
$(4)$ & 163091 & 67541 & 204835 & 64694 & $(9)$ & 304037 & 62256 & 436946 & 43137\\
$(3,1)$ & 213505 & 109698 & 237187 & 118712 & $(8,1)$ & 346483 & 110662 & 478000 & 104416\\
$(2,2)$ & 220217 & 112392 & 293532 & 133453 & $(7,2)$ & 366201 & 126913 & 494992 & 127909\\
$(2,1,1)$ & 251166 & 146829 & 300932 & 164997 & $(6,3)$ & 375983 & 137868 & 504433 & 133075\\
$(5)$ & 160206 & 68815 & 264422 & 66253 & $(5,4)$ & 379867 & 145686 & 506063 & 135493\\
$(4,1)$ & 234518 & 112856 & 294452 & 113828 & $(7,1,1)$ & 398869 & 156229 & 523168 & 163270\\
$(3,2)$ & 248644 & 120573 & 310378 & 136303 & $(6,2,1)$ & 419044 & 177667 & 535374 & 180357\\
$(3,1,1)$ & 284233 & 155015 & 332092 & 167847 & $(5,3,1)$ & 422743 & 182154 & 545904 & 185000\\
$(2,2,1)$ & 291003 & 157709 & 345012 & 182588 & $(5,2,2)$ & 428292 & 184543 & 551584 & 194836\\
$(6)$ & 202811 & 69894 & 311680 & 65482 & $(4,4,1)$ & 421476 & 187592 & 546311 & 186297\\
$(5,1)$ & 248746 & 114055 & 350562 & 115342 & $(4,3,2)$ & 433501 & 191436 & 557478 & 196364\\
$(4,2)$ & 267979 & 123461 & 369282 & 131389 & $(3,3,3)$ & 437509 & 196138 & 556449 & 195483\\
$(3,3)$ & 274121 & 128619 & 373536 & 139145 & $(10)$ & 326525 & 70845 & 464018 & 47718\\
$(4,1,1)$ & 312173 & 158174 & 386633 & 162962 & $(9,1)$ & 369690 & 114135 & 509323 & 107108\\
$(3,2,1)$ & 327296 & 165890 & 399404 & 185438 & $(8,2)$ & 385898 & 133736 & 525126 & 130383\\
$(2,2,2)$ & 330841 & 168587 & 423845 & 200179 & $(7,3)$ & 394729 & 141864 & 530458 & 136514\\
$(7)$ & 242677 & 31924 & 359264 & 28638 & $(6,4)$ & 400705 & 146343 & 535326 & 140031\\
$(6,1)$ & 291180 & 113518 & 398645 & 113450 & $(5,5)$ & 401654 & 148700 & 536219 & 140721\\
$(5,2)$ & 301928 & 104187 & 419227 & 132005 & $(8,1,1)$ & 412982 & 157913 & 553436 & 164624\\
$(4,3)$ & 312418 & 108954 & 421502 & 132060 & $(7,2,1)$ & 426578 & 177614 & 566496 & 183126\\
$(5,1,1)$ & 333569 & 159394 & 439272 & 164450 & $(6,3,1)$ & 434968 & 185660 & 571153 & 188640\\
$(4,2,1)$ & 350304 & 168669 & 457392 & 180452 & $(6,2,2)$ & 442472 & 190867 & 578317 & 197153\\
$(3,3,1)$ & 365197 & 173873 & 460223 & 188259 & $(5,4,1)$ & 440097 & 189195 & 575774 & 190404\\
$(3,2,2)$ & 367376 & 176462 & 470738 & 203023 & $(5,3,2)$ & 450220 & 197618 & 584169 & 200720\\
$(8)$ & 275635 & 53174 & 398637 & 36748 & $(4,4,2)$ & 452525 & 200115 & 584002 & 201829\\
$(7,1)$ & 319433 & 100667 & 444846 & 101528 & $(4,3,3)$ & 455274 & 201226 & 585609 & 204722\\
$(6,2)$ & 341708 & 119137 & 460173 & 123856 &  &  &  &  & \\
\bottomrule\end{tabular}\end{table}

We initialized the costs by adding costs for the individual bundle sizes, then optimized one offset per pattern on simulated profiles. We rounded each candidate to the price grid and selected the best on a separate validation set before any holdout draws. For each fixed menu use \cref{eq:confidence} with $N=2^{25}$ and $t=36$. We use PCG64 with the seeds in \cref{tab:tengrid}, assuming independent uniform indices for the confidence statement. We draw 32-bit indices in batches of $2^{15}$ profiles, with the item index varying fastest. The uniform and $\mathrm{Beta}(1,2)$ boxes follow \cref{app:confidence}. For $\Irr$ divide the quantile axis into $5\cdot10^7$ equal bins and use the piecewise linear inverse CDF. For the arcsine law use $2^{18}$ equal quantile bins and round the value at the left endpoint down to multiples of $10^{-8}$. Its width in value is bounded by $\pi/2^{19}+10^{-8}<601\cdot10^{-8}$. The bound on the box payment accounts for all ties.

For a deterministic alternative on $\U$, $\B$ and $\Irr$, run the deterministic five-good mechanisms of \cref{tab:hold} on disjoint halves. Incentives and revenues add. For the arcsine law sell each good by second price with reserve $v(t)$ at $t=3/5$. Exactly one bid clears the reserve with probability $3t^2(1-t)$. The second highest quantile has density $6q(1-q)$, and it sets the price whenever it exceeds $t$. The ten-good revenue and welfare are
\[
 10\left[3t^2(1-t)v(t)+\int_t^1 6q(1-q)v(q)\dx q\right],
 \qquad 10\int_0^1 3q^2v(q)\dx q=10\left(\frac12+\frac{3}{\pi^2}\right).
\]
We evaluate these expressions by interval arithmetic after integration by parts.

\end{document}